\documentclass[10pt,twocolumn]{article}
\usepackage[a4paper,margin=1.9cm,columnsep=0.75cm]{geometry}
\usepackage{times}
\usepackage[T1]{fontenc}
\usepackage{amsmath,amssymb}
\usepackage{graphicx}
\usepackage{xcolor}
\usepackage{booktabs}
\usepackage{array}
\usepackage{caption}
\usepackage{authblk}
\usepackage{enumitem}
\usepackage{amsthm}
\usepackage{longtable}
\newtheorem{theorem}{Theorem}
\newtheorem{lemma}{Lemma}
\usepackage[colorlinks=true,linkcolor=blue,citecolor=blue,urlcolor=blue]{hyperref}
\setlist{nosep,leftmargin=*}
\graphicspath{{figs/}}
\newcolumntype{L}[1]{>{\raggedright\arraybackslash}p{#1}}

\title{\textbf{From Qubit Readout to DRBG Seed: A Per-Backend, Held-Out Entropy Account of a Cloud Quantum Randomness Service on Superconducting Hardware}}
\author[1]{Hussain Billah\thanks{Corresponding author: research@sonicium.ltd. ORCID iDs: H.~Billah \href{https://orcid.org/0009-0009-5686-619X}{0009-0009-5686-619X}; N.~Masud \href{https://orcid.org/0000-0002-8760-2826}{0000-0002-8760-2826}; M.M.H.~Sarker \href{https://orcid.org/0009-0007-6236-4394}{0009-0007-6236-4394}.}}
\author[1]{Nasrullah Masud}
\author[1]{Md Murad Hossain Sarker}
\affil[1]{Sonicium Quantum Lab Ltd., 5th Floor, Opolok, 225 Senpara Parbata Ln, Mirpur-10, Dhaka-1216, Bangladesh}
\date{Version 10, December 2026}

\begin{document}
\maketitle

\begin{abstract}
\noindent
We report an engineering case study of a randomness service that measures qubits on IBM Heron processors, conditions the readout, and seeds SP~800-90A generators with it. We follow the entropy from the qubit to the seed, and state at each step what is measured, what is assumed and what it costs.

\emph{Source.} IBM's record of the executed program, re-simulated exactly, explains the per-qubit bias of two 135-qubit characterization jobs. On one production channel of \texttt{ibm\_marrakesh}, verified input to NIST's SP~800-90B tools assesses at 0.853 bit/sample (1{,}701{,}800 samples; ideal controls 0.857--0.867). A pre-registered assessment of all 135 channels on \texttt{ibm\_fez} gives a median of 0.839 bit/sample on $10^6$ samples per channel (controls 0.820--0.886); the pre-registered hypothesis that calibration predicts per-qubit bias is not supported.

\emph{Source to seed.} Every conditioning credit is estimated on one backend and validated on held-out data of the same backend: for \texttt{ibm\_fez}, a job eleven hours apart and two-fold cross-validation; for \texttt{ibm\_marrakesh}, the last 701{,}800 samples. No channel fails a pre-specified most-common-value or predictor check, and the held-out estimates match same-size ideal controls. For SHA-256 conditioning of 512-sample blocks, 134 of 135 channels earn a full-entropy output. Bounding the cost of the health tests and the validation gate as selection events (at most 0.15 bit) and testing channel independence on 9{,}045 pairs, we prove that each 384-bit seed has min-entropy of at least 383.7 bits under SP~800-90B's source model and stated independence assumptions; AES-256 CTR-DRBG needs 256. On held-out data the conditioned path pools 0.49--0.50 bit per raw sample and the gate rejects no slice.

\emph{Health tests, failure handling, provenance.} Assessed-entropy cutoffs catch faults the deployed defaults miss (1{,}000-trial seeded injection). Reseed and refusal invariants held in more than 24{,}000 requests on SQLite and Postgres, including \texttt{kill -9} and database failure; four defects were found, three fixed. Signed ledgers reject any rewrite made without the keys.

The bound covers the vetted path of a revised code version that is tested but not deployed, not the deployed Von Neumann path. There is no restart test, no adversary with side information, and no certification.
\end{abstract}


\section{Introduction}
\label{sec:intro}

Measurement of a superposed qubit is a textbook source of unpredictability~\cite{herrero2017qrng,ma2016qrng}. The strongest results certify this against a stated adversary, by Bell violation~\cite{pironio2010} or by complexity-theoretic arguments on a remote processor~\cite{liu2025certified}. Dedicated photonic sources reach Gbit/s rates with composable proofs~\cite{zheng2019,gehring2021homodyne,bruynsteen2023}.

A \emph{service} built on shared cloud qubits sits elsewhere. Its operator does not own the device. It sees bitstrings, not analogue signals, and its delivery rate comes from a deterministic generator, not from the qubits. Such a service rests on three questions:
\begin{enumerate}
\item What does the hardware actually produce, and how much entropy does it carry?
\item What do conditioning and health testing do to that output?
\item Does the service refuse rather than substitute when it cannot fund a reseed?
\end{enumerate}

\paragraph{Research question.} What can source measurements, conditioning experiments and reseed-failure tests each establish about a cloud quantum randomness service?

\paragraph{Contributions.}
\begin{enumerate}
\item \textbf{Executed-circuit characterization} with a controlled evaluation of a readout model (Section~\ref{sec:char}).
\item \textbf{Reproducible production-source measurements}: one channel in depth, then all 135 channels in a pre-registered assessment (Sections~\ref{sec:noise}--\ref{sec:e2}).
\item \textbf{A source-to-seed entropy account}: credits estimated per backend and validated on held-out data, and a bound on the seed's min-entropy that includes the cost of every selection step between the qubit and the seed (Section~\ref{sec:account}).
\item \textbf{Conditioning, health-test, reseed and refusal measurements}, and what a provenance record does and does not prove (Sections~\ref{sec:replay}--\ref{sec:prov}).
\end{enumerate}

\paragraph{What changed in this version.} A conference review of version~9 found that its central link, from source to seed, was incomplete: the seed-entropy bound was not derived; the conditioning credit had been applied to the data it was estimated from, and once to a different backend's data; the presentation was too compressed to check; and an auxiliary readout analysis contained an unresolved inconsistency. Section~\ref{sec:account} derives the bound and re-estimates every credit per backend on held-out data. Section~\ref{sec:snapshots} resolves the inconsistency, and Section~\ref{sec:replay} reconciles two replay counts that differed without explanation. Each step from raw output to seed is now written out with its numbers, and every channel's credit and validation is listed in Appendix~F. The correction record lists every change.

\paragraph{Value proposition and scope.} For a customer, the service offers SP~800-90A output whose seeds are funded only by extracted, gated hardware bits, and an explicit refusal when no such seed exists. For the vetted-conditioning path, this version bounds the min-entropy of each seed under stated assumptions. It does not offer certified, device-independent or information-theoretically secure randomness, and the quantum origin of a delivered byte cannot be shown by testing that byte (Section~\ref{sec:threat}).

\section{Related work}
\label{sec:related}
Li et~al.~\cite{ibmcloudsi2021} implement a source-independent protocol on IBM's cloud processors, and Kumar et~al.~\cite{ibmclouddi2022} evaluate a Hadamard scheme with SP~800-22. Neither models bias from calibration, assesses a production channel under SP~800-90B, or tests a delivery service. Photonic generators~\cite{zheng2019,gehring2021homodyne,bruynsteen2023,symul2011} are the right comparison for source rate, which we do not compete on. The NIST beacon~\cite{nistbeacon} publishes signed, hash-chained public randomness. We borrow its principle that records should be checkable by a third party, and Section~\ref{sec:prov} measures how far our records meet it. We use SP~800-90A~\cite{nist80090a}, SP~800-90B~\cite{nist80090b}, SP~800-90C~\cite{nist80090c} and SP~800-22~\cite{nist80022}. The selection argument of Section~\ref{sec:account} is the elementary min-entropy bound under conditioning on an event, as used in randomness extraction~\cite{vadhan2012}. NIST cautions that SP~800-22 does not establish suitability for cryptographic applications~\cite{nist80022}, and we use it only as a diagnostic.

\section{System and threat model}
\label{sec:threat}

\subsection{Pipeline}
\label{sec:arch}
\begin{figure*}[t]
\centering
\includegraphics[width=0.82\textwidth]{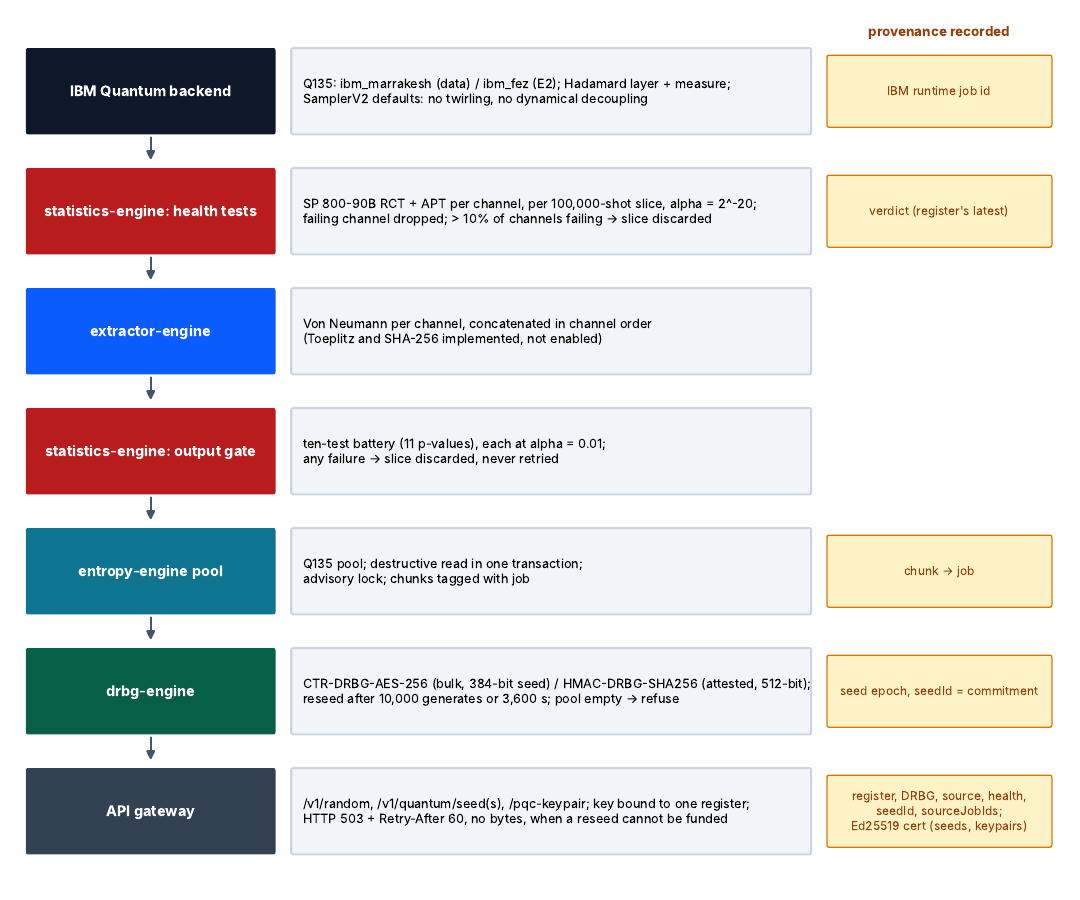}
\caption{Deployed path and the provenance recorded at each stage (right). In the deployed code the health verdict carried on responses is the register's latest. In the v9 code it is the verdict on the seed's own acquisitions, and the harvest and reseed records are signed (Section~\ref{sec:arch}).}
\label{fig:arch}
\end{figure*}

Figure~\ref{fig:arch} shows the deployed path. The service presented here has one source register, Q135: 135 qubits of \texttt{ibm\_marrakesh}, used for every August dataset in this paper. The configuration moves Q135 to \texttt{ibm\_fez} from 2026-10-25, because \texttt{ibm\_marrakesh} was paused for maintenance; that change is not yet deployed. The pre-registered E2 jobs (Section~\ref{sec:e2}) ran the same 135-qubit register on \texttt{ibm\_fez}. No other register is part of this work.
Production runs a Hadamard gate on every qubit and measures, through SamplerV2 with no options, so twirling and dynamical decoupling are off. A job is harvested in slices of 100{,}000 shots, and each slice passes the following stages in order.

\paragraph{1. Health tests.} The SP~800-90B \S4.4 Repetition Count Test (RCT) and Adaptive Proportion Test (APT) run per channel on the raw slice. The APT uses non-overlapping windows of 1{,}024 and $\alpha=2^{-20}$. The deployed default assumes $H=0.5$ bit/sample, which gives cutoffs of 41 (RCT) and 793 (APT). A failing channel is excluded from the slice. If more than 10\% of channels fail, the slice is discarded as a device-level fault, because trimming that many columns would launder a broken source. An earlier all-or-nothing rule pooled nothing from 47 consecutive jobs, because one degraded qubit among 135 is ordinary.

\paragraph{2. Extraction.} Von Neumann (VN) extraction runs per channel, and the channel outputs are concatenated in channel order. Toeplitz hashing and SHA-256 conditioning are implemented but not enabled. SHA-256 is the only one of the three that SP~800-90B lists as vetted.

\paragraph{3. Validation gate.} The extracted slice, about 3.4\,Mbit for 135 channels, goes through ten tests at $\alpha=0.01$ each:
\begin{itemize}
\item monobit, block frequency ($M=128$), runs, longest run of ones (SP~800-22 block sizes);
\item DFT (first $2^{17}$ bits), serial ($m=2$, both $p$-values), approximate entropy ($m=2$);
\item cumulative sums forward and backward, lag-1 autocorrelation.
\end{itemize}
The slice is pooled only if every applicable test passes. A failing slice is discarded and never retried, because no raw material remains from which to derive different output. Earlier versions of this paper called this a nine-test battery. The deployed code runs the ten tests above (11 $p$-values).

\paragraph{4. Pool.} The pool reads destructively. A dispensed chunk is zero-overwritten and deleted in the transaction that serves it, and each chunk carries the job that produced it. The guarantee is row-level. It does not reach the database's write-ahead log, the page cache or wear-levelled flash.

\paragraph{5. Expansion.} Bulk output comes from CTR-DRBG-AES-256 without a derivation function, seeded with exactly 384 bits. Attested seeds come from HMAC-DRBG-SHA256 with 512 bits. There is one instance per mechanism. An instance reseeds after 10{,}000 generate calls or 3{,}600\,s. If the pool cannot fund a reseed, the request is refused with HTTP 503 and no bytes, and the public API adds \texttt{Retry-After: 60}.

\paragraph{Code measured in this version.} Two code states are measured, and every result names its state.
\begin{itemize}
\item \emph{Deployed} (commit \texttt{1673d23}, as in version 8).
\item \emph{v9} (commit \texttt{2baa8fa}). This adds, behind configuration:
\begin{itemize}
\item per-channel health-test cutoffs from each channel's assessed $H$;
\item SHA-256 block conditioning: each channel's 512-sample blocks within a slice are hashed to 256 bits, and a channel contributes only if its assessed $H$ earns a full-entropy output (above 0.5479 bit/bit at SP~800-90C's tolerance $2^{-32}$);
\item a signed, hash-chained \emph{harvest ledger} with one record per slice, giving the job, the shot range, both verdicts and the outcome;
\item the executed layout read from IBM's job record, and an export manifest of acquisition boundaries;
\item a signed, persistent \emph{reseed ledger}, and certificates of format 1.1 that sign the seed's epoch, its commitment and the SHA-256 of its reseed record;
\item a seed's health verdict taken from its own acquisitions rather than the register's latest.
\end{itemize}
\end{itemize}
The v9 code, now at commit \texttt{920d0e8}, is tested but not yet deployed. That commit adds only the register move and the plan's deviations to the measured commit \texttt{2baa8fa}; no service logic changed. Conditioning and per-channel cutoffs stay disabled until every channel has an assessed $H$ (Appendix~E).

\subsection{Threat model and trust assumptions}
Table~\ref{tab:threat} states what the design defends against and what it assumes.

\begin{table}[t]
\centering\scriptsize\setlength{\tabcolsep}{3pt}
\caption{Threat model.}
\label{tab:threat}
\begin{tabular}{@{}L{2.1cm}L{5.6cm}@{}}
\toprule
Item & Statement \\
\midrule
Assets & Unpredictability of delivered bytes and seeds to anyone but the recipient; integrity of attested seeds \\
In scope & Network observer (TLS assumed); a customer who wants to check a record offline; silent loss of the noise source (stuck, biased or correlated readout); pool exhaustion; process restart; database failure \\
Out of scope & A malicious or compromised operator; a malicious or compromised IBM (hardware, digitisation, result delivery); side channels on the service host; quantum adversaries holding side information \\
Trusted & IBM's execution and results; AES-256 and SHA-256 as PRF and hash; the operator's host; custody of the two signing keys (attestation, harvest) \\
Security notion & SP~800-90A output with seeds funded only by extracted, gated hardware bits; no formal model or proof, and no certification \\
\bottomrule
\end{tabular}
\end{table}

Under these assumptions, delivered bytes are as unpredictable as CTR-DRBG output under a secret 384-bit seed. The hardware's role is to supply that seed. Trusting IBM is not a formality. The raw results of every job remain stored at IBM and can be retrieved with the operator's credentials. Von Neumann extraction and SHA-256 conditioning are both deterministic, so anyone who holds those results, IBM included, can recompute the pooled bits, and with the dispense order the seeds. The service does not delete job results after harvest, and we have not verified IBM's retention. Deleting results after harvest, or conditioning with a key that never leaves the service, would close this path. Output tests cannot distinguish a quantum seed from any other, so a claim about origin rests on signed records and on the custody of the signing keys (Section~\ref{sec:prov}).

\section{Executed-circuit characterization}
\label{sec:char}

\subsection{Which circuit ran}
\label{sec:executed}
Two characterization jobs ran on Q135 with a rotation circuit rather than the production Hadamard (Table~\ref{tab:jobs}). The circuit is strongly biased by design, which makes extraction and readout effects visible. Its authored form applies $H,[H,R_X(\pi/4),R_Z(\pi/5),H,R_Y(\pi/3),T]^{\times3}$ to every qubit and measures. It has no two-qubit gates.

Run~2's export contains the program read back from IBM's job resource through the Runtime API. That is IBM's record of what ran, not a local reconstruction. We composed every qubit's gates exactly as $2\times2$ unitaries, with a parser that refuses any line it cannot read (Appendix~C):
\begin{itemize}
\item \emph{Authored circuit:} 19 gates per qubit, $p_1=0.06788$ on all 135 qubits.
\item \emph{IBM's executed program:} 38 \texttt{rz} and 19 \texttt{sx} per qubit, $p_1=0.851617$ on all 135 qubits.
\end{itemize}
The two are not equivalent on any qubit. The executed program has exactly one \texttt{sx} per authored gate, including the diagonal $R_Z$ and $T$, which need none, so the error arose in the submitting tool's lowering. IBM's record lists physical qubits 0--134, a trivial layout. Run~1's export predates the \texttt{ibm/} folder, but its authored circuit is byte-identical to Run~2's (SHA-256 in Appendix~A), and its data agree with the executed ideal (Section~\ref{sec:bias}). In version 9 we asked IBM for both August jobs with the account's current key, and IBM answered ``job not found'' for both. Run~1's executed program therefore cannot be retrieved, although its calibration snapshot can (Section~\ref{sec:readout}). The export does not record the transpiler options or the Qiskit version: IBM's job metadata returns null for the version.

The results below therefore characterize the hardware under this verified executed circuit. They are not a validation of the authored design.

\begin{table}[t]
\centering\scriptsize\setlength{\tabcolsep}{3pt}
\caption{The two characterization jobs.}
\label{tab:jobs}
\setlength{\tabcolsep}{4pt}
\begin{tabular}{@{}lll@{}}
\toprule
 & Run 1 & Run 2 \\
\midrule
IBM job & \texttt{da7t9260ukec7383nggg} & \texttt{da9jknse74ec73ajrn8g} \\
Executed & 2026-08-27 & 2026-08-29 \\
Backend & \multicolumn{2}{c}{\texttt{ibm\_marrakesh} (Heron r2)} \\
Qubits / shots & \multicolumn{2}{c}{135 / 100{,}000} \\
Twirling & \multicolumn{2}{c}{gate + meas.; 32 rand.\ $\times$ 3{,}125 shots} \\
Decoupling & \multicolumn{2}{c}{XpXm} \\
Exec.\ program & not exported & IBM record \\
Calib.\ snapshot & not exported & exported \\
\bottomrule
\end{tabular}
\end{table}

\subsection{Bias relative to the executed circuit}
\label{sec:bias}
\begin{figure}[t]
\centering
\includegraphics[width=\linewidth]{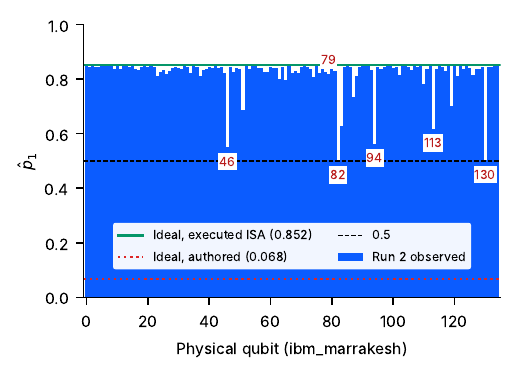}
\caption{Run 2 per-qubit $\hat p_1$ by physical qubit. Green: ideal for IBM's executed program. Red dotted: ideal for the authored circuit, which is not what ran.}
\label{fig:bias}
\end{figure}

The medians of per-qubit $\hat p_1$ are $0.8426$ (Run~1) and $0.8424$ (Run~2). 106 and 99 qubits lie within $0.02$ of $0.8516$, and 12 in each run lie below $0.8$ (Figure~\ref{fig:bias}). Per-qubit values correlate across the two jobs, 62 hours apart, with $r=0.804$. Qiskit's bit order, in which string position $k$ is qubit $134-k$, is the one under which bias lines up with calibration (Section~\ref{sec:readout}). Our first two versions had reversed it.

\subsection{Readout model, with baselines and uncertainty}
\label{sec:readout}
Run~2's export includes IBM's calibration snapshot at execution time. In version 9 we retrieved the snapshot in force for each run from IBM's backend history (\texttt{backend.properties} at the job's time). For Run~2 the retrieved snapshot matches the exported one to $5.4\times10^{-6}$, so Run~1 is now analysed with its own snapshot, taken 1.2\,h before it ran. Under Qiskit's bit order, $\hat p_1$ falls with readout error (Spearman $\rho=-0.63$ in both runs). Under the reversed order there is no association.

Measurement twirling flips a random half of each qubit's shots before readout and un-flips the recorded bit. This averages the two assignment errors $e_{01}=P(1|0)$ and $e_{10}=P(0|1)$:
\begin{equation}
\hat p_1=\tfrac12+\big(p_1^{\rm ideal}-\tfrac12\big)\big(1-e_{01}-e_{10}\big).
\label{eq:sym}
\end{equation}
The static model $\hat p_1=p_1^{\rm ideal}(1-e_{10})+(1-p_1^{\rm ideal})e_{01}$ ignores the twirl. Neither model has a free parameter.

\paragraph{Uncertainty.} Each model makes one prediction per qubit from one snapshot, so the unit of replication is the qubit ($n=135$). Shot noise per qubit, about $10^{-3}$, is far below the residuals, and we do not treat shots as replications. Intervals are percentile bootstraps over qubits (10{,}000 resamples, fixed seed), paired when models are compared.

\begin{table}[t]
\centering\scriptsize\setlength{\tabcolsep}{2.5pt}
\caption{Per-qubit prediction of $\hat p_1$ from each run's own calibration snapshot (Run~1's retrieved from IBM in version 9). MAE with 95\% bootstrap CI over qubits; Pearson $r$ where the prediction varies.}
\label{tab:readout}
\begin{tabular}{@{}lllr@{}}
\toprule
Model & Run 2 MAE & Run 1 MAE & $r$ (2 / 1) \\
\midrule
Constant $0.8516$ & 0.029 [0.019, 0.040] & 0.025 [0.017, 0.035] & -- \\
Constant, obs.\ median & 0.023 [0.014, 0.035] & 0.020 [0.012, 0.030] & -- \\
Static assignment & 0.023 [0.013, 0.036] & 0.016 [0.010, 0.024] & 0.43 / 0.84 \\
Twirled, Eq.~\eqref{eq:sym} & \textbf{0.013} [0.009, 0.019] & \textbf{0.013} [0.009, 0.018] & 0.87 / 0.87 \\
\bottomrule
\end{tabular}
\\[3pt]\parbox{\linewidth}{\scriptsize Paired MAE difference, twirled $-$ static: Run 2 $-0.009$ [$-0.019$, $-0.002$]; Run 1 $-0.003$ [$-0.009$, $+0.001$]. Without qubits 79 and 82 (Run 2): twirled 0.012, static 0.015, median 0.021.}
\end{table}

\begin{figure*}[t]
\centering
\includegraphics[width=0.92\textwidth]{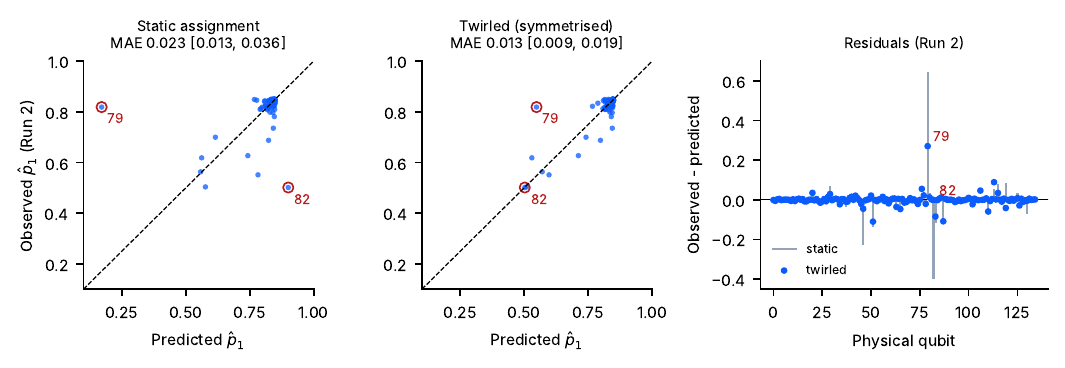}
\caption{Predicted versus observed Run~2 $\hat p_1$ for the static and twirled models (titles: MAE with 95\% bootstrap CI over qubits), and residuals by physical qubit. Circles mark qubits 79 and 82.}
\label{fig:model}
\end{figure*}

\paragraph{Result.} Table~\ref{tab:readout} and Figure~\ref{fig:model} give the comparison.
\begin{itemize}
\item The static model does no better than predicting the observed median for every qubit.
\item The twirled model halves the error on Run~2, and the paired interval excludes zero.
\item On Run~1, with its own snapshot, both models do better than on Run~2. The paired interval includes zero, so the twirled model's advantage is not shown there.
\item Most of the gain comes from a few qubits whose readout is nearly state-independent. Qubit 82 ($e_{01}=0.90$, $e_{10}=0.10$) is predicted at 0.90 by the static model and at 0.502 by the twirled one, and observed at 0.501.
\item Qubit 79 is the largest miss on Run~2: predicted 0.55, observed 0.82. Run~1's own snapshot gives it $e_{10}=0.028$, which predicts 0.80 against an observed 0.82. The Run~2 snapshot ($e_{10}=0.81$) evidently did not describe the qubit during that job.
\end{itemize}

\paragraph{Interpretation.} The twirled model is the expected consequence of the protocol that was run, and the data agree with it. Because both jobs were twirled, this comparison favours the model that matches the configuration and cannot show a general advantage. The controlled test is twirling on and off on the same circuit and qubits, interleaved to control drift. It was pre-registered, but its twirling-on half did not fit the version-9 QPU budget (Appendix~E). Section~\ref{sec:e2} reports the twirling-off half, on \texttt{ibm\_fez}. For the production Hadamard circuit, Eq.~\eqref{eq:sym} predicts $\hat p_1=\tfrac12$ under twirling, and the static model predicts $\tfrac12+\tfrac12(e_{01}-e_{10})$ without it. That is a sharper test than the rotation circuit offers.

\subsection{Min-entropy and sequence effects}
\label{sec:hmin}
Summed per-qubit point estimates give 37.6 and 38.7 bit per 135-bit shot. The service sizes extractors from the SP~800-90B Most Common Value bound at the worst channel applied to all channels, which gives 30.7 and 30.8 bit per shot. Measurement twirling makes the recorded bit of 11 (Run~1) and 17 (Run~2) qubits depend on the twirl pattern: their $\hat p_1$ varies across randomizations by more than three binomial standard deviations. Point estimates for those channels overstate their hardware entropy.

Earlier versions reported lag-1 autocorrelation and a VN yield shortfall that were artifacts of a value-sorted export. In IBM's result order, mean per-qubit $|r_1|$ is $0.007$ and $0.012$, and VN keeps $0.279$ of pairs in both runs, as theory predicts for these biases. After per-qubit VN extraction no channel remains significantly biased (Bonferroni, $\alpha=0.01$).

\section{One production channel on ibm\_marrakesh under SP 800-90B}
\label{sec:noise}

\subsection{Data, encoding and verification}
The service can capture an acquisition's raw shots for assessment. A captured acquisition is never extracted or pooled. Its export for one channel concatenates that channel's samples across captures, oldest first, in one of three encodings defined in the service's code:
\begin{itemize}
\item \texttt{90b}: one sample per byte;
\item \texttt{bin}: eight samples per byte, MSB first, packed across capture boundaries, with only the final byte zero-padded;
\item \texttt{csv}.
\end{itemize}

The data are the \texttt{bin} export of channel~134 of Q135: 212{,}725 bytes for 1{,}701{,}800 samples, so no padding. We converted it with \texttt{numpy.unpackbits} (MSB first) to the \texttt{90b} format, alphabet $\{0,1\}$. Three checks establish the conversion (Appendix~C):
\begin{enumerate}
\item \emph{Round trip.} Re-encoding our samples with the service's own encoder, in 100{,}000-sample segments, reproduces the packed file byte for byte. The \texttt{90b} encoding is identical to our file.
\item \emph{Independent cross-check.} An independent implementation in the service's assessment report gives the same count of ones (856{,}532). It also gives the same lag-1 to lag-15 autocorrelations to within $5\times10^{-6}$.
\item \emph{Bit order identified.} Unpacking LSB first changes those autocorrelations by up to $1.5\times10^{-3}$, so the lags identify the order.
\end{enumerate}
Order matters to the estimators. The LSB-first stream assesses at 0.880 instead of 0.853.

We ran NIST's reference tools, \texttt{ea\_non\_iid} and \texttt{ea\_iid}, at commit \texttt{87c104d0} with options \texttt{-i -v} and bits-per-symbol 1. Appendix~C lists the commands and file hashes. Three controls of the same size came from the operating system's CSPRNG. Seventeen per-acquisition controls came from a seeded PCG64 generator.

\paragraph{What ``channel 134'' is, and why the capture is clean.} Channels are numbered 0 to 134, so channel 134 is the register's last channel, the 135th. Under Qiskit's convention it is classical bit~0. The service's history records a defect relevant to this capture.
\begin{itemize}
\item Until commit \texttt{8bf4d88} (2026-10-15), a channel that failed its health tests was removed before a characterization capture was stored. Every later column then shifted by one, so a per-channel read would mix two qubits.
\item Three Q135 captures were stored this way, with 134 columns instead of 135. The record does not say which channel was removed from them.
\item Since that commit, captures are stored whole, and per-channel reads skip any capture narrower than the register.
\end{itemize}
A 134-column capture has no channel 134, so this channel's export can come only from full-width captures, which were never shifted. Its 1{,}701{,}800 samples are therefore one qubit's readout. The record does not say why this channel was the one exported. Conclusions in this section concern this channel only. Section~\ref{sec:e2} assesses all 135 channels.

\subsection{Results}
\begin{table}[t]
\centering\scriptsize\setlength{\tabcolsep}{2pt}
\caption{SP~800-90B assessment of channel 134 raw readout (NIST tools, verified input) against equally sized controls. Bits per 1-bit sample.}
\label{tab:noise}
\begin{tabular}{@{}L{2.9cm}rr@{}}
\toprule
 & Channel 134 & Controls \\
\midrule
Samples & 1{,}701{,}800 & same \\
$\hat p_1$ & 0.50331 ($z=+8.6$) & -- \\
MCV & 0.9877 & 0.995--0.997 \\
Collision & 0.9166 & 0.898--0.929 \\
Markov & 0.9900 & -- \\
Compression (limiting) & 0.8531 & 0.857--0.867 \\
t-Tuple / LRS & 0.931 / 0.920 & 0.938--0.940 / 0.935--0.996 \\
MultiMCW / Lag & 0.995 / 0.996 & -- \\
MultiMMC / LZ78Y & 0.988 / 0.988 & -- \\
\textbf{Non-IID $H_{\rm original}$} & \textbf{0.8531} & 0.857--0.867 \\
Per acquisition ($17\times10^5$) & 0.721--0.817 & 0.706--0.835 \\
\quad mean & 0.765 & 0.765 \\
IID: $\chi^2$ independence & $p=0.50$, pass & -- \\
IID: $\chi^2$ goodness of fit & $p=1.9{\times}10^{-4}$, \textbf{fail} & -- \\
IID: permutation tests & 19 of 19 pass & -- \\
\bottomrule
\end{tabular}
\\[2pt]{\scriptsize Per-acquisition files are below the tool's $10^6$-sample minimum. They are diagnostic only and are compared with controls of the same size (Mann--Whitney $p=0.84$).}
\end{table}

Table~\ref{tab:noise} gives the results.
\begin{itemize}
\item The non-IID estimate is 0.853. The limiting estimator is the compression test, which also limits ideal data at this size: the three controls give 0.857--0.867. The deficit below one bit is therefore mostly estimator conservatism.
\item The channel-specific cost shows in the MCV estimate: 0.988 against 0.995--0.997, the price of a 0.33\% excess of ones.
\item On the first $10^6$ samples the tool gives 0.8568. That equals the figure in the service's own report, whose implementation is independent.
\item Per acquisition, the estimates fall in the same range as controls of the same size, with the same mean.
\end{itemize}

\begin{figure*}[t]
\centering
\includegraphics[width=0.86\textwidth]{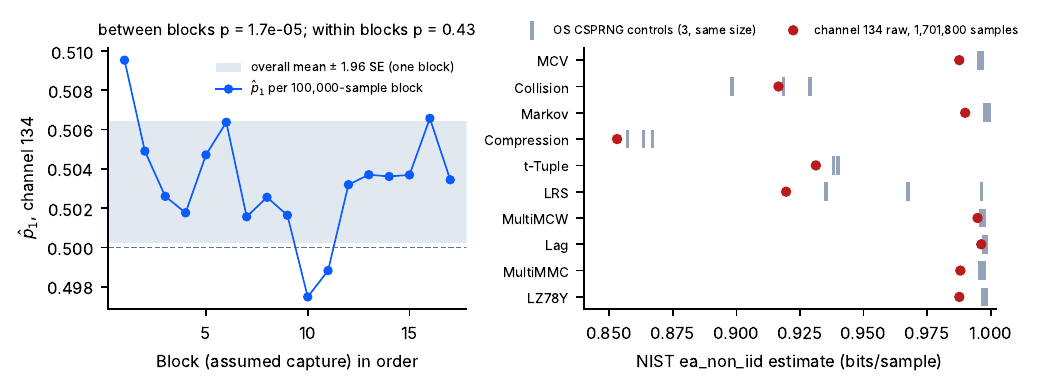}
\caption{Channel 134 raw readout. Left: ones fraction per assumed 100{,}000-sample acquisition; constant within, stepping between. Right: NIST \texttt{ea\_non\_iid} estimators for the channel (red) and three equally sized CSPRNG controls (grey).}
\label{fig:raw134}
\end{figure*}

\paragraph{The bias steps between acquisitions.} The goodness-of-fit failure has a specific cause (Figure~\ref{fig:raw134}).
\begin{itemize}
\item Across the 17 assumed 100{,}000-sample acquisitions, $\hat p_1$ ranges from 0.4975 to 0.5095 ($\chi^2_{16}=50.8$, $p=1.7\times10^{-5}$).
\item Within acquisitions, 10{,}000-sample windows vary only as noise allows ($p=0.43$).
\item Windows offset by half an acquisition show a weaker effect ($p=0.013$), as a step at the boundaries would produce and a smooth drift would not.
\end{itemize}
For a Hadamard state without twirling, $\hat p_1=\tfrac12+\tfrac12(e_{01}-e_{10})$, so a 0.3\% bias needs an assignment asymmetry of only about 0.7\%. That is plausibly the readout calibration in force for each job. Lags 1--16 show no serial correlation (largest $|z|=1.75$).

\paragraph{Credit for the entropy account.} The figure of 0.853 describes the whole capture. Under the rules of Section~\ref{sec:account}, the credit for this channel is estimated on its first $10^6$ samples (0.8568) and validated on the remaining 701{,}800 (0.8591), which were not used to estimate it.

The acquisition boundaries of this capture are inferred from the sample count ($17\times100{,}000+1{,}800$), because the capture predates any record of them and the \texttt{bin} format has no field for them. The v9 code records them: every slice's harvest record carries its job and shot range, and a manifest endpoint gives each acquisition's sample range within an export. The protocol in Appendix~E uses them.

\section{All 135 channels on ibm\_fez (pre-registered)}
\label{sec:e2}

\paragraph{Plan and deviations.} The hardware plan was committed before any job ran (Appendix~E). The QPU budget allowed only its twirling-off half (E2). Because \texttt{ibm\_marrakesh} was paused for maintenance, the register moved to \texttt{ibm\_fez}, a Heron~r2 processor with 156 qubits. Each change was committed before the jobs it concerned. Ten jobs ran on 2026-10-25 between 06:18 and 06:27~UTC:
\begin{itemize}
\item the production Hadamard circuit with 100{,}000 shots each;
\item the layout pinned to physical qubits 0--134 and confirmed on IBM's record of every executed program;
\item twirling and dynamical decoupling off;
\item Qiskit~2.6.1 with qiskit-ibm-runtime~0.48.0, and 28\,s of QPU time per job.
\end{itemize}

\paragraph{Data.} The data were handled as follows:
\begin{itemize}
\item every file matches its recorded SHA-256;
\item the acquisition boundaries are recorded, not inferred;
\item each channel's $10^6$ samples, the ten acquisitions in submission order, re-encode byte for byte through the service's own encoder, for all 135 channels.
\end{itemize}
Channels are numbered here by physical qubit. The service's ``channel'' $c$ is physical qubit $134-c$, so version~8's channel~134 corresponds to qubit~0 on this device.

\paragraph{Readout bias.} Per-qubit $\hat p_1$ over the ten jobs has a median of 0.5036, and the median $|\hat p_1-\tfrac12|$ is 0.0058 (interquartile range 0.0025--0.0092). At $10^6$ samples, 110 of 135 qubits are significantly biased (Bonferroni, $\alpha=0.01$). Qubit~72 is the outlier at $\hat p_1=0.286$. Four qubits (68, 72, 89, 133) change significantly between jobs, and the largest change of any qubit across the ten jobs is 0.016.

\paragraph{Primary hypothesis H1: not supported.} The pre-registered statistic is the mean over the ten jobs of $\mathrm{MAE}(\text{static})-\mathrm{MAE}(\text{constant at the job's median})$, computed with the calibration snapshot in force. It is $+0.0049$, with a Bonferroni-adjusted 97.5\% interval of $[+0.0022, +0.0081]$. The static model is therefore \emph{worse} than a constant, and its Pearson correlation with the observed values is $-0.49$.

The pre-registered test is thus negative. Version~9 added two exploratory observations, that the two calibration snapshots of the day disagree and that the previous one correlates with the observed bias at $r=0.85$ while the one in force correlates at $r=-0.49$, and left their conflict unresolved. It is resolved next.

\subsection{Why the two snapshots disagree}
\label{sec:snapshots}
We compare the per-qubit readout asymmetry $a_q=(e_{01}-e_{10})/2$, which is the static model's prediction of $\hat p_1-\tfrac12$ for a Hadamard state, with the observed bias $b_q=\hat p_1-\tfrac12$ (Table~\ref{tab:snap}). Two jobs give $b_q$: E2 (2026-10-25, 06:18~UTC) and the exploratory job (2026-10-24, 19:40~UTC). Two snapshots give $a_q$: the previous one (18:48~UTC, 52~min before the exploratory job) and the one in force for E2 (06:00~UTC).

\begin{table}[t]
\centering\scriptsize\setlength{\tabcolsep}{2.5pt}
\caption{Snapshot asymmetry against observed bias on \texttt{ibm\_fez}. Pearson $r$ / Spearman $\rho$, with and without qubit~72.}
\label{tab:snap}
\begin{tabular}{@{}L{3.5cm}ll@{}}
\toprule
Pair & all 135 & without q72 \\
\midrule
Previous snapshot vs E2 bias & 0.85 / 0.21 & 0.32 / 0.19 \\
In-force snapshot vs E2 bias & $-0.49$ / $-0.10$ & $-0.23$ / $-0.08$ \\
Previous vs in-force asymmetry & $-0.48$ / 0.00 & $-0.20$ / 0.02 \\
E2 bias vs exploratory-job bias & 0.91 / 0.74 & 0.57 / 0.73 \\
\bottomrule
\end{tabular}
\end{table}

\begin{itemize}
\item \emph{Both reported correlations are one qubit.} Qubit~72's asymmetry is $-0.286$ in the previous snapshot and $+0.080$ in the one in force; its observed bias is $-0.214$ in both jobs. Its leverage alone produces $r=0.85$ with the first snapshot and $r=-0.49$ with the second. Without it, or by rank, neither snapshot predicts the bias of the other 134 qubits ($\rho=0.19$ and $-0.08$). There is no conflict: both snapshots fail, as H1 found.
\item \emph{The bias is a stable property of each channel.} Between the two jobs, eleven hours and one recalibration apart, the observed bias keeps its rank order ($\rho=0.73$), and the median change, 0.0037, is below the median bias, 0.0058.
\item \emph{The snapshots do not measure it.} The two snapshots' asymmetries are uncorrelated by rank ($\rho=0.00$), although their individual error rates agree ($\rho=0.79$ for $e_{01}$, 0.78 for $e_{10}$). Every calibration value is a multiple of $1/4096$, consistent with 4{,}096 shots per prepared state, which gives a binomial standard deviation of 0.0016 for the asymmetry. The typical change between snapshots matches that (robust s.d.\ 0.0023), but a few qubits jump by about 0.1 (qubits 63, 51, 103, 33), so the overall s.d.\ is 0.015, nine times binomial. Against a bias whose typical size is 0.006, the asymmetry from one snapshot is mostly noise.
\end{itemize}
The resolution is therefore that the no-twirl bias of a channel is stable and measurable from its own output, but is not the readout asymmetry that a periodic calibration reports, which is too noisy at this scale and may not be its only source; single-qubit gate error in the Hadamard is another candidate, which we have not tested. The same pattern explains the twirled model's mixed result on \texttt{ibm\_marrakesh} (Section~\ref{sec:readout}): its gain is concentrated in two qubits. None of this enters the entropy account of Section~\ref{sec:account}, which uses only each channel's measured output.

\begin{figure*}[t]
\centering
\includegraphics[width=0.92\textwidth]{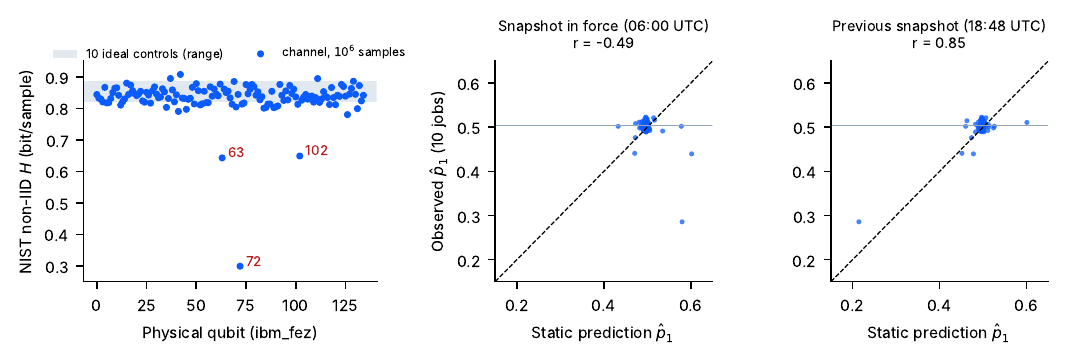}
\caption{Q135 on \texttt{ibm\_fez}, ten pre-registered acquisitions. Left: NIST non-IID $H$ per channel on $10^6$ samples, against the range of ten ideal controls of the same size. Middle and right: observed $\hat p_1$ against the static readout prediction from the snapshot in force (pre-registered) and from the previous snapshot (exploratory). The grey line is the median.}
\label{fig:e2}
\end{figure*}

\paragraph{SP~800-90B on every channel.} Table~\ref{tab:e2} and Figure~\ref{fig:e2} give the results.
\begin{itemize}
\item The pooled estimate has a median of 0.839 bit/sample (interquartile range 0.820--0.856), against 0.820--0.886 for ten ideal controls.
\item The compression estimator limits 132 channels and the collision estimator limits 3.
\item 32 channels fall below the lowest control. Across channels, $H$ falls with $|\hat p_1-\tfrac12|$ ($r=-0.92$), so these are largely the biased channels.
\item The worst channels are qubit~72 (0.299), qubit~63 (0.643) and qubit~102 (0.649).
\item Per acquisition, the estimates match same-size controls (medians 0.758 and 0.763; Mann--Whitney $p=0.13$). Only 2.4\% of channel-acquisitions, in 5 channels, fall below the lowest control.
\item NIST's IID tests pass on 125 of 135 channels. Ten fail the permutation tests, and five of those (68, 72, 89, 124, 133) also fail the chi-square tests. Four of the five are the qubits whose bias changed between jobs. One of the ten ideal controls also failed the chi-square tests, so a few failures are expected at this sample size. In any case the non-IID estimate, which every channel receives, is the one that counts.
\end{itemize}

\begin{table}[t]
\centering\scriptsize\setlength{\tabcolsep}{2.5pt}
\caption{Q135 on \texttt{ibm\_fez}: SP~800-90B, health tests and conditioning on all 135 channels (ten acquisitions of $10^5$ shots). Intervals are Wilson 95\%.}
\label{tab:e2}
\begin{tabular}{@{}L{3.6cm}L{3.9cm}@{}}
\toprule
Item & Result \\
\midrule
Non-IID $H$, $10^6$ samples & median 0.839; IQR 0.820--0.856; range 0.299--0.908 \\
Ideal controls ($10\times10^6$) & 0.820--0.886 \\
Channels below the lowest control & 32 (bias-driven, $r=-0.92$) \\
Per acquisition ($10^5$) & median 0.758 (controls 0.763) \\
IID tests (\texttt{ea\_iid}) & 125 of 135 pass all; 10 fail (controls: 9 of 10 pass) \\
Health alarms, default $H=0.5$ & 0 of 1{,}350 [0, 0.28\%] \\
Health alarms, assessed $H$ per channel & 9 of 1{,}350, 0.67\% [0.35, 1.26]; at most 2 per acquisition \\
SHA-256 credit (assessed $H>0.5479$) & 134 of 135 channels (qubit~72 excluded); validated on held-out data in Section~\ref{sec:account} \\
\bottomrule
\end{tabular}
\end{table}

\paragraph{Health tests and conditioning (B2, B3).} At the deployed default, the health tests raised no alarm in 1{,}350 channel-acquisitions. At each channel's assessed $H$ they raised 9 alarms (0.67\%), in 9 different channels. That is more than the 0.29\% seen on ideal data (Section~\ref{sec:faults}), but at most two channels per acquisition, far from the 10\% cap of 13. The service's own per-channel function gave the same verdicts as our vectorised test on the first acquisition.

Qubit~72 raises no alarm at either setting. Its own assessed $H$ (0.299) gives the most lenient cutoffs, because the tests detect a change from the assessed behaviour, not a bias that was already measured. The conditioning rule handles such a channel instead: below 0.5479 bit/sample a channel earns no SHA-256 credit, so qubit~72 would be excluded and the other 134 credited. These credits are estimated on E2 itself; Section~\ref{sec:account} validates them on data they were not estimated from. We re-ran the fault study of Section~\ref{sec:faults} at the new cutoffs, with the same seeds and trial counts, at the median assessed $H$ (0.839: cutoffs 25 and 649) and the lower quartile (0.820: 26 and 656).
\begin{itemize}
\item A 10{,}240-sample segment with 65\% ones is caught in 99.9\% and 99.8\% of trials, against 0.1\% at the default.
\item On ideal data these cutoffs alarm on 0.29\% and 0.12\% of slices.
\end{itemize}
The 0.67\% seen on the ten real acquisitions is therefore somewhat higher than on ideal data, which is expected for channels with small real departures from the assessed behaviour.

\paragraph{One exploratory job.} One earlier job on \texttt{ibm\_fez} (2026-10-24, same circuit and settings) was inspected before E2 was moved to that device, so it is reported separately and never pooled. Its per-qubit $\hat p_1$ correlates with E2's at $r=0.91$. Its static readout model, against that job's own snapshot, again does not beat a constant: MAE 0.012 against 0.008. Qubit~72 is again the worst channel (0.302 at $10^5$ samples).

\paragraph{What this establishes.} For Q135 on \texttt{ibm\_fez}, every channel now has a pre-registered SP~800-90B estimate from $10^6$ consecutive samples, with recorded boundaries and a pinned layout. These estimates are the estimation set for the \texttt{ibm\_fez} credits of Section~\ref{sec:account}, where all but one channel qualifies for vetted conditioning on held-out data. It does not provide a restart test or a twirling-on comparison, and it does not cover the August \texttt{ibm\_marrakesh} register. Version~8's channel-134 result stays a statement about \texttt{ibm\_marrakesh}.

\section{From raw output to seed: a per-backend, held-out entropy account}
\label{sec:account}

\begin{figure*}[t]
\centering
\includegraphics[width=\textwidth]{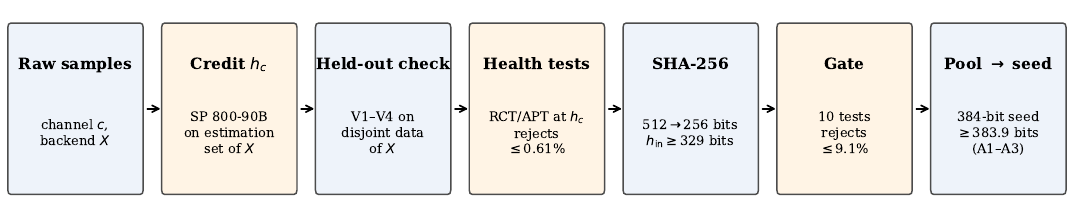}
\caption{The source-to-seed chain for the SHA-256 path of the v9 code, with the quantity each step contributes to the seed bound (Theorem~\ref{thm:seed}). Selection rates are one-sided 95\% upper bounds; the seed bound holds under assumptions A1--A3.}
\label{fig:chain}
\end{figure*}

Sections~\ref{sec:noise} and~\ref{sec:e2} estimate entropy. This section uses those estimates to bound the min-entropy of the seed that the service finally hands to the DRBG, step by step, so that a reader can check each step and the number it contributes. It answers three questions left open in version~9: whether a credit was ever applied to the data it was estimated from, whether a credit from one backend was applied to another, and what the selection steps between source and seed cost. Figure~\ref{fig:chain} gives the chain.

\subsection{Rules fixed before the analysis}
\label{sec:rules}
The analysis plan for this section was written and hashed before any quantity in it was computed (Appendix~A gives its SHA-256; the hash is not externally time-stamped, so it documents the plan's content, not its date). It fixes two rules.
\begin{description}[leftmargin=0.6cm,style=sameline]
\item[R1] \emph{Per backend.} A credit applied to data from backend $X$ is estimated only from other data from $X$. No \texttt{ibm\_marrakesh} estimate is applied to \texttt{ibm\_fez} data, or the reverse.
\item[R2] \emph{Held out.} Estimation and validation sets are disjoint whole acquisitions, separated in time. A credit is never applied to the data it was estimated from.
\end{description}
Version~9 broke R2 in two places. Configuration~B of Section~\ref{sec:replay} credited the channel-134 capture with 0.853, the estimate from that same capture. The statement that 134 of 135 \texttt{ibm\_fez} channels qualify for conditioning used each channel's estimate on the data it would condition. Both statements remain true as descriptions, but neither is a validated credit. This section replaces them.

\subsection{The sets}
\label{sec:sets}
Table~\ref{tab:sets} lists the estimation and validation sets.

\begin{table}[t]
\centering\scriptsize\setlength{\tabcolsep}{2pt}
\caption{Estimation and validation sets (rules R1, R2). Samples are per channel.}
\label{tab:sets}
\begin{tabular}{@{}L{1.75cm}L{2.85cm}L{2.95cm}@{}}
\toprule
Backend & Estimation set (credit $h_c$) & Validation set \\
\midrule
\texttt{ibm\_fez}, primary & E2: ten jobs, 2026-10-25 06:18--06:27 UTC; $10^6$ & Job \texttt{dbegja7g}, 2026-10-24 19:40 UTC; $10^5$; in no estimate \\
\texttt{ibm\_fez}, fold 1 & E2 acquisitions 0--4; $5\times10^5$ & E2 acquisitions 5--9 \\
\texttt{ibm\_fez}, fold 2 & E2 acquisitions 5--9; $5\times10^5$ & E2 acquisitions 0--4 \\
\texttt{ibm\_}\allowbreak\texttt{marrakesh} ch.~134 & First $10^6$ samples (acquisitions 0--9) & Remaining 701{,}800 (10--16, tail) \\
\bottomrule
\end{tabular}
\\[2pt]{\scriptsize The folds have $5\times10^5$ samples, below the tool's $10^6$ minimum, so they are a sensitivity analysis. Only channel~134 was exported from \texttt{ibm\_marrakesh}, so no 135-channel credit is claimed there.}
\end{table}

The primary \texttt{ibm\_fez} validation set is the exploratory job of Section~\ref{sec:e2}: the same circuit, settings, layout and 135 qubits, run eleven hours before E2 under the previous calibration. Version~9 reported it separately and never pooled it, so it was in no estimate. For \texttt{ibm\_marrakesh} the credit is the NIST estimate on the first $10^6$ samples, 0.8568, rather than the 0.8531 of the whole capture used in version~9.

\subsection{Validation criteria}
\label{sec:criteria}
Each credited channel is tested on its validation set against four criteria fixed in the plan.
\begin{description}[leftmargin=0.6cm,style=sameline]
\item[V1] \emph{Most-common-value sanity check}, as in SP~800-90B \S3.1.4.3: the count of the most common value in the $n$ held-out samples must not exceed the binomial critical value for $p=2^{-h_c}$ at $\alpha=0.01/135$.
\item[V2] \emph{Predictors.} Every SP~800-90B predictor estimate (MultiMCW, Lag, MultiMMC, LZ78Y) and the Markov estimate on the held-out data must be at least $h_c$. These are the estimators that detect serial structure a new data set might reveal.
\item[V3] \emph{Health tests.} RCT and APT at the cutoffs implied by $h_c$, per 100{,}000-sample slice, as the v9 code runs them.
\item[V4] \emph{Diagnostic.} The held-out non-IID estimate against seeded ideal controls of the same size. It is not a pass/fail criterion, because at $10^5$ samples the compression estimator varies by $\pm0.07$ on ideal data.
\end{description}
A channel failing V1 or V2 would have its credit replaced by the smallest held-out estimate that failed. None did.

\subsection{Results of the validation}
\label{sec:heldout}

\begin{table}[t]
\centering\scriptsize\setlength{\tabcolsep}{2pt}
\caption{Held-out validation of every credit. V1, V2 failures are counted over channels; V3 over channel-slices.}
\label{tab:heldout}
\begin{tabular}{@{}L{2.7cm}L{2.3cm}L{2.5cm}@{}}
\toprule
 & \texttt{ibm\_fez} (135 ch.) & \texttt{ibm\_marrakesh} (ch.~134) \\
\midrule
Credit $h_c$ & median 0.839 [0.299, 0.908] & 0.8568 \\
V1 failures; smallest margin & 0 of 135; 3{,}395 counts (3.4\% of $n$) & pass; 35{,}263 counts \\
V2 failures; smallest margin & 0 of 135; 0.062 bit & pass; 0.130 bit \\
V3 alarms & 0 of 135 & 0 of 8 \\
V4 held-out estimate & median 0.760 [0.302, 0.861] & 0.8591 \\
V4 ideal controls, same size & 0.698--0.836 (20) & 0.814--0.876 (5) \\
\midrule
Fold 1 / fold 2: V1, V2 failures & 0 / 0; 0 / 0 & -- \\
Fold 1 / fold 2: V3 alarms & 3 of 675 / 1 of 675 & -- \\
\bottomrule
\end{tabular}
\end{table}

\begin{figure*}[t]
\centering
\includegraphics[width=0.96\textwidth]{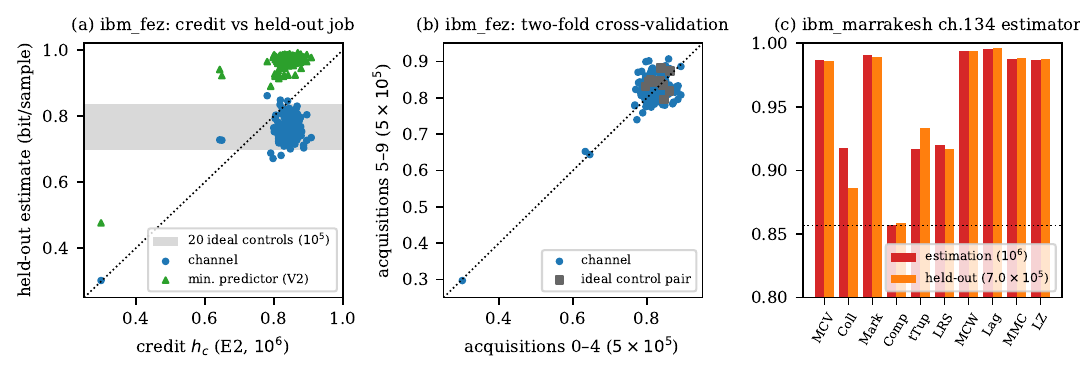}
\caption{Held-out validation. (a) \texttt{ibm\_fez}: credit from E2 against the non-IID estimate on the held-out job (circles) and the smallest predictor estimate there (triangles, V2); grey: range of 20 ideal controls of $10^5$. Every triangle lies above the diagonal. (b) Two-fold cross-validation within E2, with ten pairs of ideal controls. (c) \texttt{ibm\_marrakesh} channel~134: every estimator on the estimation and held-out sets; dotted: the credit.}
\label{fig:heldout}
\end{figure*}

Table~\ref{tab:heldout} and Figure~\ref{fig:heldout} give the results. Appendix~F lists every channel.
\begin{itemize}
\item \emph{\texttt{ibm\_fez}, primary.} No channel fails V1 or V2. The smallest V2 margin is 0.062 bit: on every channel every predictor sees less structure in the held-out job than the credit allows. The health tests raise no alarm. The held-out estimates are indistinguishable from same-size controls (Mann--Whitney $p=0.30$). Four channels (3, 41, 45, 72) fall below the lowest of 20 controls, against 6.4 expected, and qubit~72 is the one already excluded by the conditioning rule.
\item \emph{\texttt{ibm\_fez}, folds.} No channel fails V1 or V2 in either direction, and the health tests alarm on 4 of 1{,}350 channel-slices. The half-to-half change in a channel's estimate has a median of 0.028, against 0.037 for ten pairs of ideal controls (Mann--Whitney $p=0.997$). Its tail is heavier: 26 channels change by more than the largest control pair, against 12.3 expected ($p=2\times10^{-4}$). We take this as a sign that half-sized estimates of a slightly non-stationary source are noisier than for ideal data, and check below that the conclusions survive the most conservative credit, $\min(h_{c,\rm full},h_{c,A},h_{c,B})$, whose median is 0.030 below $h_c$.
\item \emph{\texttt{ibm\_marrakesh}.} The held-out 701{,}800 samples give 0.8591, above the credit, with every estimator within the range of same-size controls. V1 to V3 pass.
\end{itemize}

\subsection{Assumptions of the seed bound}
\label{sec:assumptions}
The bound rests on SP~800-90B's model of a noise source and on two independence assumptions. We state them so that each can be attacked.
\begin{description}[leftmargin=0.6cm,style=sameline]
\item[A1] \emph{SP~800-90B source model, per channel.} If $B_1,B_2,\dots$ are disjoint 512-sample blocks of channel $c$ in data not used to estimate $h_c$, then $H_\infty(B_i\mid B_1,\dots,B_{i-1})\ge512\,h_c$. This is the model under which SP~800-90B credits $n$ samples with $n\,h$ bits. The held-out validation tests its consequences on new data; it does not prove it, and the restart test that SP~800-90B uses to probe it was not run (E3).
\item[A2] \emph{Channels independent.} Blocks of different channels in the same acquisition are independent.
\item[A3] \emph{Acquisitions independent.} Different acquisitions (separate IBM jobs) are independent.
\end{description}
The trust assumptions of Table~\ref{tab:threat} apply throughout: IBM executes the circuit and returns its results faithfully, and SHA-256 behaves as SP~800-90B's vetted-function model assumes.

\paragraph{Test of A2.} On the $10^6$ E2 shots, the correlation between every pair of channels in the same shot (9{,}045 pairs) has a median magnitude of 0.0007, the value expected for independent channels (0.0008), and a maximum of 0.0044. None is significant after Bonferroni correction at $\alpha=0.01$, and their distribution matches the null (Kolmogorov--Smirnov $p=0.10$). The same holds between a channel and every other channel in the next shot (18{,}090 pairs, maximum 0.0045, none significant). The largest pair correlation corresponds to at most $1.4\times10^{-5}$ bit of mutual information per sample. A3 concerns separate jobs. Its observable consequences are the absence of carry-over between acquisitions, which the lag tests within acquisitions and the step analysis between them (Section~\ref{sec:noise}) support, and it is part of the reason SP~800-90B requires a restart test, which remains open.

\subsection{Step by step}
\label{sec:steps}
We follow one 512-sample block of channel $c$ from the hardware to the seed. Every quantity is either measured on held-out data or follows from a stated formula.

\paragraph{Step 0: samples.} A block is 512 consecutive samples of one physical qubit within one acquisition. Physical qubit $q$ is column $134-k$ of Qiskit's bitstring position $k$, under the pinned layout confirmed on IBM's record (Section~\ref{sec:e2}). Blocks never cross acquisitions; a remainder shorter than 512 is discarded.

\paragraph{Step 1: input credit.} By A1, the block carries $h_{\rm in}=512\,h_c$ bits of min-entropy, with $h_c$ from the estimation set of the same backend (R1, R2). For the lowest credited \texttt{ibm\_fez} channel (qubit~63, $h_c=0.643$) this is 329 bits; for the median channel, 429 bits; for \texttt{ibm\_marrakesh} channel~134, 438.7 bits.

\paragraph{Step 2: health tests.} RCT and APT run on the whole 100{,}000-sample slice of the channel at the cutoffs implied by $h_c$. A failing channel's blocks are dropped from that slice. This is a selection on the data, and its cost is bounded in Step 5.

\paragraph{Step 3: conditioning.} The block is hashed with SHA-256 to 256 bits. SP~800-90B \S3.1.5.1.2 credits the output of a vetted function with
\begin{equation}
h_{\rm out}=-\log_2\max\!\big(\psi,\;U\,P_{\rm low}\big),
\label{eq:hout}
\end{equation}
where $P_{\rm high}=2^{-h_{\rm in}}$, $P_{\rm low}=(1-P_{\rm high})/(2^{n_{\rm in}}-1)$, $n=\min(n_{\rm out},n_w)$, $\psi=2^{n_{\rm in}-n}P_{\rm low}+P_{\rm high}$ and $U=2^{n_{\rm in}-n}+\sqrt{2n\,2^{n_{\rm in}-n}\ln2}$, with $n_{\rm in}=512$ and $n_{\rm out}=n_w=256$. The output is full entropy in SP~800-90C's sense, $h_{\rm out}\ge256(1-2^{-32})$, when $h_c>0.5479$. At $h_c=0.643$, $256-h_{\rm out}$ is below $10^{-12}$ bit, so every credited block gives a full-entropy output with a large margin. Qubit~72 ($h_c=0.299$) is below the threshold and contributes nothing. Under the most conservative fold credit the lowest credited channel is at 0.633, still far above the threshold, so the set of credited channels does not change.

\paragraph{Step 4: validation gate.} The outputs of all credited channels in the slice are concatenated and pass the ten-test gate at $\alpha=0.01$. A failing slice is discarded whole. This is a second selection.

\paragraph{Step 5: the cost of selection.} Let $E$ be the event that a given block's output enters the pool: its channel passes the health tests, the slice is not discarded as a device fault, and the slice passes the gate. Any event can lower min-entropy by at most the logarithm of its probability.

\begin{lemma}
\label{lem:sel}
For any random variable $Y$ and event $E$ with $P(E)>0$, $H_\infty(Y\mid E)\ge H_\infty(Y)-\log_2\!\big(1/P(E)\big)$.
\end{lemma}
\begin{proof}
$P(Y=y\mid E)=P(Y=y,E)/P(E)\le P(Y=y)/P(E)\le2^{-H_\infty(Y)}/P(E)$ for every $y$.
\end{proof}
We bound $P(E)\ge1-r_h-r_d-r_g$ by one-sided 95\% upper bounds on the three rejection rates:
\begin{itemize}
\item \emph{health}, $r_h=0.61\%$: 4 alarms in 1{,}493 held-out channel-slices (Table~\ref{tab:heldout});
\item \emph{device fault}, $r_d<10^{-12}$: more than 13 of 135 channels alarming, from $r_h$ and A2;
\item \emph{gate}, $r_g=9.1\%$: 27 rejections in 403 seeded ideal slices of the conditioned length, 6{,}689{,}280 bits (no rejection in 19 held-out real slices).
\end{itemize}
Hence $P(E)\ge0.903$ and the selection costs at most $d=0.15$ bit per slice.

\paragraph{Step 6: pool and seed.} The pool serves bits first in, first out, in channel order then block order within a slice. A CTR-DRBG seed takes the next 384 bits, which lie in at most three conditioned outputs and at most two slices. Which outputs fund a seed depends on which earlier slices passed, and with it on the data. A3 removes the difficulty.

\begin{lemma}
\label{lem:pos}
Under A3, if each slice's outputs enter the pool with probability at least $P(E)$, and the part of a seed drawn from a slice has min-entropy at least $h$ given that the slice was pooled, then that part has min-entropy at least $h-\log_2(1/P(E))$ unconditionally on which slice supplied it.
\end{lemma}
\begin{proof}
Let $A_j$ be the event, fixed by the slices before $j$, that slice $j$ is next to fund a seed if it is pooled. By A3, $A_j$ is independent of slice $j$, so the part $S$ satisfies $P(S=s)=\sum_jP(A_j)\,P(E_j,Y_j=s)\le2^{-h}\sum_jP(A_j)$, where $Y_j$ is the corresponding part of slice $j$. $\sum_jP(A_j)$ is the expected number of slices examined until one is pooled, at most $1/P(E)$.
\end{proof}

\begin{theorem}[Seed bound]
\label{thm:seed}
Under A1--A3 and SP~800-90B's credit for SHA-256, every 384-bit CTR-DRBG seed formed by the v9 code from credited channels satisfies
\[
H_\infty(\text{seed})\ \ge\ 384-\sum_{i}\big(256-h_{\rm out,i}\big)-2d\ \ge\ 383.7\ \text{bits},
\]
and every 512-bit HMAC-DRBG seed at least 511.7 bits. AES-256 CTR-DRBG requires 256.
\end{theorem}
\begin{proof}
By A1--A3 the at most three output parts of a seed are independent, so their min-entropies add. A part of $k$ bits of an output with $h_{\rm out}$ has at least $k-(256-h_{\rm out})$, and each output deficit is below $10^{-12}$ (Step~3). The parts come from at most two slices, each costing at most $d$ by Lemmas~\ref{lem:sel} and~\ref{lem:pos}.
\end{proof}

\paragraph{If A2 and A3 are dropped.} Without independence between outputs, a seed's min-entropy is bounded only by its largest single output part. When every pool draw is a multiple of 128 bits, every 384-bit seed contains one whole output, which carries at least $256-d$ bits given that it was pooled. drbg-engine draws 384 or 512 bits, but an operator-only bitstream export can draw any length, after which a seed may hold as little as 192 bits of any one output. Rounding exports to 256 bits would restore the alignment; it is listed as a change in Table~\ref{tab:status}. The theorem itself does not depend on alignment.

\subsection{The account on held-out data}
\label{sec:heldout-replay}
We ran the v9 harvest stages, with the service's own functions (\texttt{run\_health\_tests}, \texttt{sha256\_blocks\_condition}, \texttt{run\_battery}), on the validation sets only, with credits from the estimation sets (Table~\ref{tab:account}).

\begin{table}[t]
\centering\scriptsize\setlength{\tabcolsep}{2pt}
\caption{The SHA-256 path of the v9 code on held-out data only, with credits from the estimation sets of the same backend.}
\label{tab:account}
\begin{tabular}{@{}L{2.6cm}rrr@{}}
\toprule
 & fez, held-out job & fez, folds & marrakesh \\
\midrule
Slices & 1 & 10 & 8 \\
Health exclusions (channel-slices) & 0 & 4 & 0 \\
Excluded, credit $<0.5479$ & q72 & q72 & -- \\
Credited blocks & 26{,}130 & 260{,}520 & 1{,}368 \\
Gate rejections & 0 & 0 & 0 \\
Pooled bits & 6{,}689{,}280 & 66{,}693{,}120 & 350{,}208 \\
384-bit seeds & 17{,}420 & 173{,}680 & 912 \\
Bits per raw sample & 0.496 & 0.494 & 0.499 \\
\bottomrule
\end{tabular}
\\[2pt]{\scriptsize Fold slices: acquisitions 5--9 with fold-1 credits and 0--4 with fold-2 credits. Excluded channels by health: 81; 74 and 99; 6. marrakesh: acquisitions 10--16 and the 1{,}800-sample tail (3 blocks).}
\end{table}

Every held-out slice was pooled. Per raw sample, the credited path pools 0.49--0.50 bit, almost all of which is the 512-to-256 mapping; the min-entropy behind it is at least 0.643 bit per sample for every credited channel and at least 0.86 for \texttt{ibm\_marrakesh} channel~134.

\subsection{What the account covers}
\label{sec:covers}
\begin{itemize}
\item \emph{Covered.} The SHA-256 path of the v9 code, for credited channels on the backend whose data gave the credit, under A1--A3 and the trust assumptions. The validation shows that the credits hold on data they were not fitted to, on a different day (\texttt{ibm\_fez}) or later in the same capture (\texttt{ibm\_marrakesh}).
\item \emph{Not covered.} The deployed Von Neumann path. VN is not a vetted conditioner, and its full-entropy credit rests on an independence assumption (Section~\ref{sec:replay}). The account also does not cover a 135-channel register on \texttt{ibm\_marrakesh}, of which only one channel was exported, nor any backend or session without its own estimate. A1 awaits the restart test.
\item \emph{Not claimed.} Security against an adversary holding side information about the device, IBM's results or the operator's keys (Table~\ref{tab:threat}).
\end{itemize}

\section{Replay of the deployed pipeline and conditioning}
\label{sec:replay}

We replayed each of the 17 acquisitions through the deployed stages, using the service's own code: \texttt{health\_tests}, \texttt{von\_neumann\_extract} and \texttt{run\_battery} at $\alpha=0.01$, in the order of the harvest code (Table~\ref{tab:replay}). With one channel, a health failure would discard the slice.

\begin{table}[t]
\centering\scriptsize\setlength{\tabcolsep}{2.5pt}
\caption{Replay of the deployed pipeline on channel 134, and the gate's rejection rate on ideal input (seeded PCG64). Intervals: Wilson 95\%.}
\label{tab:replay}
\begin{tabular}{@{}L{4.4cm}r@{}}
\toprule
Stage & Result \\
\midrule
Health tests, default / assessed $H$ & 0 / 0 of 17 slices fail \\
VN output bits (1{,}700{,}000 in) & 425{,}092 \\
VN kept-pair fraction vs.\ expected & 0.50011 vs.\ 0.49996, $z=0.27$ \\
Gate rejections (real data) & 2 of 17 [3\%, 34\%] \\
\quad slice 3 & monobit, serial, cusum fwd/bwd \\
\quad slice 10 & longest run \\
Pooled bits / 384-bit seeds & 375{,}010 / 976 \\
\midrule
Gate on ideal data, 25{,}005 bits (2{,}000 trials) & 6.8\% [5.7, 7.9] \\
Gate on ideal data, 3{,}375{,}000 bits (200 trials) & 5.0\% [2.7, 9.0] \\
If the 11 $p$-values were independent & 10.5\% \\
\bottomrule
\end{tabular}
\end{table}

\paragraph{Von Neumann.} With pairs formed within an acquisition, the kept-pair fraction matches the expectation for independent samples at each acquisition's bias ($z=0.27$). The output yield of 0.25005 bit per raw bit is therefore consistent with the model: the expected yield is $\hat p_1(1-\hat p_1)\le0.25$, and a finite sample can exceed it. The output is unbiased ($z=1.47$), and the between-acquisition steps vanish ($p=0.31$). VN does this because both bits of a pair share one acquisition's bias.

\paragraph{The gate is a filter with a cost.} On ideal data the gate discards about 5--7\% of slices, less than the 10.5\% that independent tests would give, because the tests are correlated. The two rejections in 17 real slices are consistent with that rate ($P(\ge2)=0.32$). Two consequences follow:
\begin{itemize}
\item the gate removes about one slice in 15--20 of good material;
\item any later test that repeats a gate test on pooled bits is biased towards passing, because extreme slices were removed.
\end{itemize}
The pool-output assessment quoted in earlier versions (0.872 bit/bit non-IID on $10^6$ pooled bits) is subject to this selection and is not used here. Production rejection counts are logged but were not exported for this study.

\paragraph{Seed-level accounting.} The 375{,}010 pooled bits from this channel fund 976 CTR-DRBG seeds, with 226 bits left over. VN output is credited as full entropy under VN's independence assumption, which the kept-pair test and lags 1--16 support at this sample size. SP~800-90B does not list VN as a vetted conditioner, so that credit is an assumption, not a validated entropy claim.

\paragraph{Vetted conditioning (offline).} We hashed non-overlapping 512-bit inputs with SHA-256, without crossing acquisitions:
\begin{itemize}
\item 195 inputs per acquisition, using 99{,}840 of its 100{,}000 samples, with 160 discarded;
\item the 1{,}800-sample tail excluded;
\item 3{,}315 inputs giving 848{,}640 output bits.
\end{itemize}
The yield is exactly 0.5 per bit used and 0.4987 per bit captured, which is the 0.499 of earlier versions. Under the SP~800-90B formula for a vetted function (\S3.1.5.1.2), a 512-bit input is credited with a full 256-bit output for any input entropy above 0.548 bit/bit. At the assessed 0.853 the input carries 436.8 bits per 256-bit output, and even the lowest per-acquisition estimate (0.721) clears the threshold. These figures describe the capture with its own estimate; the held-out credit (0.8568, applied only to the last 701{,}800 samples) gives 438.7 bits per block (Section~\ref{sec:steps}). The output passes the IID tests.

The two-fold length advantage over VN is largely the configured 512-to-256 mapping, set against VN's yield near one quarter. It is not by itself evidence of greater secure entropy throughput. What SHA-256 adds is a credited output entropy that follows from a published formula and an assessed input, rather than from VN's independence assumption.

\paragraph{The v9 path through the real services.} At the v9 commit we harvested the whole capture as one replayed job, through the services' own applications: entropy-engine's harvest loop calling statistics-engine and extractor-engine over their HTTP interfaces. The job was harvested in 18 slices, 17 of 100{,}000 shots and a tail of 1{,}800, in two configurations (Table~\ref{tab:replay9}).
\begin{itemize}
\item In configuration A, the deployed settings, the gate rejected the same two slices as the direct replay above, with the same failing tests.
\item In configuration B, the v9 settings, all 18 slices passed the gate, against an expectation of about one rejection ($P(0\text{ of }18)=0.31$ at 6.3\%), and they pooled 2.3 times the bits.
\item Each run left 18 signed harvest records, one per slice, with its shot range. Both chains verify under the pinned key.
\end{itemize}

\begin{table}[t]
\centering\scriptsize\setlength{\tabcolsep}{2pt}
\caption{The whole channel-134 capture through the real services at commit \texttt{2baa8fa}: A = deployed settings, B = v9 settings. Gate rates on ideal input (seeded PCG64) at B's output lengths, Wilson 95\%.}
\label{tab:replay9}
\begin{tabular}{@{}L{3.3cm}rr@{}}
\toprule
 & A: VN, $H=0.5$ & B: SHA-256, $H=0.853$ \\
\midrule
Slices (harvest records) & 18 & 18 \\
Pooled / gate-discarded & 16 / 2 & 18 / 0 \\
Pooled bits & 375{,}474 & 849{,}408 \\
Bits per raw sample & 0.221 & 0.499 \\
384-bit seeds & 977 & 2{,}212 \\
Harvest chain verifies & yes & yes \\
\midrule
Gate on 49{,}920 bits (2{,}000 trials) & \multicolumn{2}{r}{6.3\% [5.3, 7.4]} \\
Gate on 6{,}739{,}200 bits (100 trials) & \multicolumn{2}{r}{3.0\% [1.0, 8.5]} \\
\bottomrule
\end{tabular}
\end{table}

\paragraph{Reconciling the two replays.} Tables~\ref{tab:replay} and~\ref{tab:replay9} differ in their totals, which version~9 did not explain. The direct replay used the 17 full acquisitions; the harvest through the services also took the 1{,}800-sample tail as an 18th slice. Recomputed from the capture, the tail gives exactly 464 VN bits ($375{,}474-375{,}010$), one more 384-bit seed (977 against 976), and three SHA-256 blocks, 768 bits ($849{,}408-848{,}640$). The same two slices fail the gate in both, with the same tests. The two tables therefore agree.

\paragraph{Configuration B is not a validated credit.} B's credit of 256 bits per 512-sample block rests on this channel's assessed $H$, estimated on the same capture that B conditions. It shows what the v9 code does, not that its credit holds. The validated version, with the credit from the first $10^6$ samples applied only to the remaining 701{,}800, is in Table~\ref{tab:account}: all eight held-out slices pooled, 350{,}208 bits and 912 seeds. A channel without an assessment contributes nothing under B. At B's output length, the v9 tests found that the gate's serial test could raise an exception when a difference that is exactly zero is computed in floating point as a small negative number. The fix computes the differences from exact integers, and the input that triggered the fault is kept as a regression test. None of our 2{,}100 trials at the fixed commit raised.

\section{Health-test fault injection}
\label{sec:faults}

We injected synthetic faults into copies of the 17 real acquisitions at random offsets, with every random choice seeded (PCG64, seed 20261023):
\begin{itemize}
\item stuck runs at and below each cutoff;
\item biased segments of 2{,}048, 10{,}240 and 51{,}200 samples;
\item whole-acquisition bias;
\item two-state Markov dependence.
\end{itemize}
Each condition had 500 or 1{,}000 trials. The tests are vectorised re-implementations of RCT and APT whose verdicts agreed with the service's own functions on every cross-checked trial, 2{,}460 in all. Detection delay is measured from fault onset to the end of the first failing run or window. In production the tests judge a whole slice before extraction, so a detected fault means none of that slice is pooled.

\begin{table*}[t]
\centering\scriptsize\setlength{\tabcolsep}{6pt}
\caption{Detection rate (\%) with Wilson 95\% CI and median delay (samples), at the deployed default $H=0.5$ (cutoffs 41/793) and the assessed $H=0.853$ (25/643).}
\label{tab:faults}
\begin{tabular}{@{}lrlrlr@{}}
\toprule
Fault & $N$ & $H=0.5$ & dly & $H=0.853$ & dly \\
\midrule
None, real data (slices) & 17 & 0 & & 0 & \\
None, ideal data (slices) & 20k & 0 [0, 0.02] & & 0.29 [0.22, 0.37] & \\
Stuck run, 24 & 500 & 0 [0, 0.8] & -- & 72.0 [67.9, 75.8] & 23 \\
Stuck run, 25 & 500 & 0 [0, 0.8] & -- & 100 [99.2, 100] & 24 \\
Stuck run, 40 & 500 & 75.8 [71.9, 79.3] & 39 & 100 [99.2, 100] & 23 \\
Stuck run, 41 & 500 & 100 [99.2, 100] & 40 & 100 [99.2, 100] & 24 \\
Bias 0.60, 10{,}240 & 1000 & 0 [0, 0.4] & -- & 18.3 [16.0, 20.8] & 5324 \\
Bias 0.65, 10{,}240 & 1000 & 0.1 [0, 0.6] & 9517 & 99.9 [99.4, 100] & 1738 \\
Bias 0.75, 10{,}240 & 1000 & 25.8 [23.2, 28.6] & 5596 & 100 [99.6, 100] & 1154 \\
Bias 0.80, 10{,}240 & 1000 & 100 [99.6, 100] & 1584 & 100 [99.6, 100] & 734 \\
Bias 0.75, 2{,}048 & 1000 & 3.1 [2.2, 4.4] & 1411 & 93.9 [92.2, 95.2] & 1131 \\
Bias 0.60, 51{,}200 & 1000 & 0 [0, 0.4] & -- & 71.1 [68.2, 73.8] & 18236 \\
Bias 0.55, whole slice & 1000 & 0 [0, 0.4] & -- & 1.0 [0.5, 1.8] & -- \\
Bias 0.60, whole slice & 1000 & 0 [0, 0.4] & -- & 88.7 [86.6, 90.5] & 25599 \\
Markov $\rho=0.7$, 10{,}240 & 1000 & 0.4 [0.2, 1.0] & 6325 & 42.2 [39.2, 45.3] & 4542 \\
Markov $\rho=0.8$, 10{,}240 & 1000 & 23.4 [20.9, 26.1] & 4803 & 100 [99.6, 100] & 697 \\
Markov $\rho=0.9$, 10{,}240 & 1000 & 100 [99.6, 100] & 492 & 100 [99.6, 100] & 88 \\
\bottomrule
\end{tabular}
\end{table*}

\begin{figure*}[t]
\centering
\includegraphics[width=0.92\textwidth]{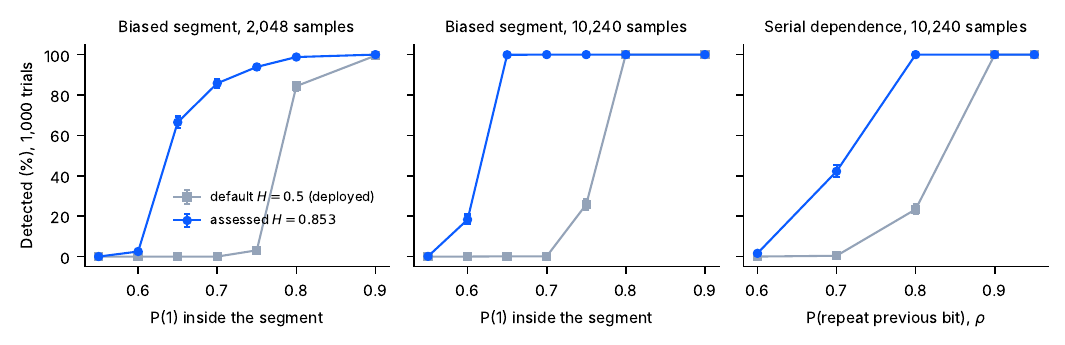}
\caption{Detection by the deployed health tests at the default and the assessed $H$, 1{,}000 seeded trials per point, with Wilson 95\% intervals.}
\label{fig:faults}
\end{figure*}

\paragraph{What the study shows.} Table~\ref{tab:faults} and Figure~\ref{fig:faults} give the results.
\begin{itemize}
\item At the deployed default, a 10{,}240-sample segment with 70\% ones, whose min-entropy is 0.51 bit/sample, is caught in 0.1\% of trials. The assessed cutoffs catch it every time, and catch 65\% ones 99.9\% of the time.
\item The same holds for serial dependence. A segment that repeats its previous bit 80\% of the time is caught in 23\% of trials at the default and in all of them at the assessed $H$.
\end{itemize}

\paragraph{The cost.} On ideal data the assessed cutoffs alarm on 0.29\% of 100{,}000-sample channel slices. That is within SP~800-90B's design allowance of $\alpha=2^{-20}$ per sample, about 10\% per slice. Across 135 channels it means about 0.4 excluded channels per acquisition. The 10\% cap, 13 channels, is then exceeded by chance with negligible probability, so the cost is about 0.3\% of extracted bits.

\paragraph{What it does not show.} Neither setting detects a mild stationary bias: 55\% ones over a whole acquisition is caught 1\% of the time. That is by design. Health tests catch gross failure. A stationary bias costs little entropy and is removed by extraction. The study supports one change: supplying the assessed $H$ to the health tests.

\paragraph{v9 code.} The v9 code takes a separate assessed $H$ for each channel. On 300 faulted slices its verdicts agreed with the study's assessed-$H$ verdicts in every case. In a two-channel slice carrying the same fault in both channels, it excluded only the channel assessed at 0.853 and kept the one left at the default 0.5. Table~\ref{tab:faults} therefore describes the v9 behaviour for a channel assessed at 0.853. The setting stays at the default in production until all channels are assessed.

\section{Reseed and refusal invariants}
\label{sec:failure}

\paragraph{Set-up.} Version 8 tested the deployed code in process, with an adapter in place of the HTTP gateway and SQLite only. At the v9 commit we ran each service's own HTTP application instead:
\begin{itemize}
\item drbg-engine served the requests with its real seed-manager registry, CTR-DRBG-AES-256 and a persistent signed reseed ledger;
\item its own gateway called entropy-engine's own \texttt{/dispense} endpoint;
\item the pool store was either SQLite or Postgres~16.
\end{itemize}
Pool contents are synthetic, seeded and labelled, so the tests exercise control logic only. The reseed interval was shortened to 40 generates, or to 0.25\,s for the timer test. Every run checks seven invariants:
\begin{description}[leftmargin=0.8cm,style=sameline]
\item[I1] Bytes only under a pool-funded seed.
\item[I2] Each epoch serves at most its interval.
\item[I3] No pool material is served twice.
\item[I4] Each seed commitment matches pool bits that were consumed.
\item[I5] Refusals carry no bytes.
\item[I6] Service resumes after refill without restart.
\item[I7] The signed reseed ledger verifies end to end under the pinned key.
\end{description}

\begin{table*}[t]
\centering\scriptsize\setlength{\tabcolsep}{3pt}
\caption{Failure-handling tests at the v9 commit through the services' own HTTP applications. Invariants I1--I7 held in every run (0 violations).}
\label{tab:failure}
\begin{tabular}{@{}L{3.6cm}L{6.4cm}L{6.4cm}@{}}
\toprule
Test & Design & Outcome \\
\midrule
T1 Depletion and refill & 50 cycles each on SQLite and Postgres; 1--5 seeds per cycle; 3 probes when empty & 12{,}600 requests: 12{,}200 served, 400 refused (all 503) \\
T2 Concurrency at the reseed boundary & 20 runs each on SQLite and Postgres; 32 threads; 3--8 seeds & 11{,}948 requests: 7{,}800 served, each epoch exactly 40; outputs distinct \\
T3 Time-triggered reseed & 0.25\,s interval, 4\,s, Postgres & 16 epochs, lifetimes 0.258--0.269\,s \\
T4 Restart & 30 restarts mid-epoch; ledger file reopened and verified each time & 31 ledger records from 31 processes, all seeds distinct, chain verifies \\
T5a Statement failure (SQLite) & 50 trials each: failure injected at scrub, delete, split-insert & 150 of 150 refused with 502; rolled back; next request served \\
T5b Session terminated (Postgres) & 30 dispenses blocked on a lock, then their database session terminated & 30 of 30: 502, no bytes, pool unchanged, recovery \\
T6 Insufficient material & 50 pools below one seed per backend; engine unreachable; empty pool on \texttt{/seed}, \texttt{/seed/batch}, \texttt{/pqc/keypair} & 503 and pool untouched (100 of 100); 502; 503 on every endpoint \\
T7 Multiple processes & 4 OS processes drain one Postgres pool of 400 seeds & 400 served, 400 distinct, none lost \\
T7b Instance start under traffic & 20 store initialisations while another process dispenses 600 seeds & 600 served, distinct, none lost; \textbf{13 initialisations and 4 dispenses aborted by deadlock} \\
T8 \texttt{kill -9} & 20 kills of a dispensing process at random times & no material served twice; 2 chunks committed but not delivered, so destroyed \\
T9 Ledger crash & torn final record; tampered record & torn tail set aside, chain verifies; tampered ledger refused at start \\
\bottomrule
\end{tabular}
\end{table*}

\paragraph{Results.} Table~\ref{tab:failure} gives the results.
\begin{itemize}
\item No invariant was violated in any run, including 24{,}548 API requests in T1 and T2.
\item Under 32 concurrent clients, every epoch served exactly its interval.
\item Four processes draining one Postgres pool took every seed once.
\item A \texttt{kill -9} never caused material to be served twice. A chunk whose transaction committed just before the kill is destroyed, which is the intended direction.
\end{itemize}

\paragraph{Defects.} The tests found four defects.
\begin{enumerate}
\item In the deployed code, short seed material answered 500 instead of 503 (version 8). It is fixed in v9, and all four seed endpoints answer 503.
\item A database failure inside entropy-engine reached clients as 500 instead of 502. Found by the v9 tests and fixed; T5 shows 502 in all 180 trials.
\item The gate's serial test could raise an exception (Section~\ref{sec:replay}). Fixed.
\item \emph{Not yet fixed.} When a new instance initialises its Postgres store while another serves traffic, its idempotent schema statements, which take table-level locks, can deadlock with live dispenses. In T7b, Postgres aborted 13 of 20 initialisations and 4 dispenses. No material was lost or served twice, and an aborted dispense answers 502, but a rolling deployment would see failed starts and refused requests. The remedy is to skip schema statements once the schema is at the current version, or to run them in a separate migration step.
\end{enumerate}
None of these defects ever served a byte without a funded seed.

\section{What a provenance record proves}
\label{sec:prov}

Every \texttt{/random} response names its seed epoch, a seed commitment (\texttt{seedId}, a domain-separated SHA-256 of the seed) and the jobs that funded the seed. Seeds and keypairs also carry an Ed25519 certificate~\cite{bernstein2012}.

\paragraph{Deployed code (version 8 finding).} The format-1.0 certificate signs the material digest, the DRBG reseed counter and the issue time. It does not sign \texttt{seedId}, the epoch or the job list, which link to a reseed log and a harvest record kept unsigned. A verifier therefore detected every single-record modification but accepted a consistent rewrite of the two unsigned records.

\paragraph{v9 code.} Three records now carry signatures:
\begin{itemize}
\item every slice leaves a harvest-ledger record, chained by SHA-256 and signed with the harvest key, written in the transaction that pools its bits;
\item every reseed leaves a reseed-ledger record, chained, signed with the attestation key and fsynced before any output exists under the seed; the record lists the harvest records it consumed;
\item the format-1.1 certificate signs, in addition, the seed's epoch, its commitment and the SHA-256 of its reseed record.
\end{itemize}
A response thus points to a signed reseed record, which points to signed harvest records.

\paragraph{One complete chain.} We ran the chain through the real services at the v9 commit, with test keys (Appendix~C). Each service's own HTTP application was used, and calls between services went through their own gateways. Only quantum-runtime was replaced, by a replay of recorded shots.
\begin{enumerate}
\item The acquisitions are real: slices 3 and 4 of the channel-134 capture, replayed as one job.
\item entropy-engine harvested them at the assessed $H$ with SHA-256 conditioning. Both slices passed the health tests and the gate, and each pooled 49{,}920 bits. (Under Von Neumann the gate rejects slice 3; Section~\ref{sec:replay}.)
\item drbg-engine drew a seed, wrote its signed reseed record and served it through \texttt{/seed} with a format-1.1 certificate.
\end{enumerate}

An independent verifier, written against the published formats only and pinning both public keys in advance, checks five things:
\begin{description}[leftmargin=0.8cm,style=sameline]
\item[V1] The certificate signature verifies under the pinned attestation key.
\item[V2] The material digest matches the seed.
\item[V3] The reseed record named by the certificate verifies and chains under the pinned attestation key, and its epoch and commitment match the certificate.
\item[V4] The harvest records named by the reseed record exist, and the harvest chain verifies under the pinned harvest key.
\item[V5] Those slices were pooled after passing the health tests and the gate.
\end{description}

\begin{table}[t]
\centering\scriptsize\setlength{\tabcolsep}{3pt}
\caption{Verifier outcome on the v9 example chain and on modified copies. The last column gives the deployed code's outcome (version 8) where the same modification applies.}
\label{tab:tamper}
\begin{tabular}{@{}L{3.5cm}lll@{}}
\toprule
Modification & v9 & Failing check & Deployed \\
\midrule
None & accept & -- & accept \\
One byte of the seed & reject & V2 & reject \\
Reseed counter or issue time & reject & V1 & reject \\
\texttt{seedId} or epoch & reject & V1, V3 & reject (V3) \\
Certificate names another record & reject & V1, V3--V5 & n/a \\
Job substituted in reseed record & reject & V3 & reject (V4) \\
Health or gate verdict changed & reject & V4, V5 & reject (V5) \\
Harvest record removed & reject & V4, V5 & n/a \\
Shot range changed & reject & V4 & n/a \\
\textbf{Consistent rewrite, without the keys} & \textbf{reject} & V1, V3, V4 & \textbf{accept} \\
Consistent rewrite by the key holder & accept & -- & accept \\
\bottomrule
\end{tabular}
\end{table}

\paragraph{Results.} Table~\ref{tab:tamper} gives the outcomes.
\begin{itemize}
\item Every modification made without the keys is rejected, including the consistent rewrite that the deployed code accepts.
\item A consistent rewrite re-signed with the operator's keys is accepted.
\end{itemize}
The second result is the trust that remains: a record proves what the key holder signed, not physical origin.

The keys are not yet published at an independently anchored location. The plan is a Git tag, a DNS record and a fixed web path, with a key pinned when two agree. Until then, verification rests on how the verifier obtained the keys. The delivered datasets of Section~\ref{sec:eval} predate all of these records.

\section{Delivery diagnostics}
\label{sec:eval}

Every delivered byte is CTR-DRBG output, which passes any battery whatever its seed. These checks test the generator and the delivery path for gross defects, such as repeated output, a stuck state or encoding errors. They say nothing about the source.

We analysed in full two collections of 32-byte responses from Q135, each drawn by one client:
\begin{itemize}
\item 173{,}900 responses, 44.5\,Mbit, on 2026-09-30 and 10-05;
\item 200{,}150 responses, 51.2\,Mbit, on 2026-10-13.
\end{itemize}
Four earlier collections, 712{,}844 responses, were analysed with the same tools in the service's records. We found:
\begin{itemize}
\item no repeated 32-, 16- or 8-byte unit;
\item adjacent-response Hamming distances matching Binomial(256,\,$\tfrac12$) ($\chi^2$ $p=0.80$ and 0.51);
\item monobit $p=0.37$ and 0.77; byte histogram $p=0.44$ and 0.32;
\item lags 1--256 with largest $|z|$ of 2.99 and 2.91 ($p=0.51$, 0.61 for the maximum of 256).
\end{itemize}

All 15 SP~800-22 tests ran on $10^6$-bit sequences, 44 and 51 per collection, in both bit orders. Every non-template test passed. Nine non-overlapping-template sets fell below the proportion bound, all with uniform $p$-values (Appendix~D): 0 and 2 for the first collection (MSB/LSB), and 4 and 3 for the second. Among 148 templates, 1.4 and 2.2 such sets per run are expected by chance ($P(\ge4\mid2.2)=0.17$).

A lag-17 correlation seen as the maximum of 256 lags in an earlier 130-Mbit corpus ($3.45\sigma$) was tested twice as a pre-specified hypothesis on disjoint data. The tests gave $z=+2.81$ and $z=-1.99$, and $z=0.45$ pooled. We withdraw it as chance.

\section{Rates}
\label{sec:rates}
Three rates apply, and they are different quantities.
\begin{itemize}
\item \emph{Raw hardware rate.} Each characterization job produced 13.5\,Mbit in 28.2\,s of QPU time, before queueing and extraction.
\item \emph{Extracted source rate.} Over wall-clock time including IBM's queue, the two jobs gave 3{,}542 and 939\,bit/s.
\item \emph{Delivered rate.} One client received 13--18\,kbit/s with 32-byte requests. CTR-DRBG itself runs at about 1.8\,GB/s.
\end{itemize}
Quantum entropy is consumed per reseed, 384 bits per 10{,}000 generate calls, not per delivered byte.

\section{Discussion}
\label{sec:discussion}

\paragraph{Answer to the research question.} Each kind of evidence establishes something different.
\begin{itemize}
\item \emph{Source measurements} establish what the executed circuit produces on this hardware, why individual qubits deviate (readout, symmetrised by twirling), and an SP~800-90B estimate for every production channel. Most channels are close to ideal data. The few that fall short do so through bias that is measured, and the conditioning rule excludes the one that is too low. They also show that a periodic calibration snapshot does not predict untwirled per-qubit bias better than a constant.
\item \emph{The entropy account} links the two ends. Credits estimated per backend hold on held-out data, and the seed's min-entropy is bounded with every selection step charged (Theorem~\ref{thm:seed}).
\item \emph{Conditioning experiments} establish what each stage does to that output. VN removes the step at the expected yield. SHA-256 credits full entropy for any input above 0.548 bit/bit. The gate costs 5--7\% of good slices and biases later tests towards passing. The deployed health-test cutoffs are too lenient to catch a source that has lost half its entropy.
\item \emph{Failure tests} establish that the reseed and refusal logic keeps its invariants under concurrency, multiple processes, restarts, \texttt{kill -9}, database failure and short material. They found four defects, three now fixed and one open, none of which served a byte.
\end{itemize}
None of them establishes the origin of a delivered byte. That rests on records. In the v9 code those records are signed end to end, so the trust narrows to the custody of two keys (Section~\ref{sec:prov}).

\paragraph{Claims and evidence.} Table~\ref{tab:claims} sets out each claim with its evidence and its limit.

\begin{table*}[t]
\centering\scriptsize\setlength{\tabcolsep}{3pt}
\caption{Claims, evidence and limits.}
\label{tab:claims}
\begin{tabular}{L{5.0cm}L{6.4cm}L{4.6cm}}
\toprule
Claim & Evidence & Limit \\
\midrule
The jobs ran IBM's recorded program, $p_1=0.8516$ & Exact re-simulation of IBM's record (Run 2); data agreement (both runs) & Run 1 by data only; transpiler settings not recorded \\
Twirled readout model explains per-qubit bias & MAE 0.013 [0.009, 0.019] vs.\ 0.023 for static and constant & Twirled jobs only; not significant on Run 1; twirling-on control not run \\
Production raw readout assesses at 0.853 bit/sample & Verified input; NIST tools; controls; per-acquisition check & One channel on \texttt{ibm\_marrakesh}; boundaries inferred \\
All 135 channels: median 0.839 & Pre-registered E2 on \texttt{ibm\_fez}; NIST tools; controls & One device; no restart test \\
Credits hold on held-out data of the same backend & V1--V4 on a separate job, two folds and a held-out tail; 0 failures & Folds below $10^6$; held-out job $10^5$ \\
Seed min-entropy $\ge$ 383.7 bits (SHA-256 path) & Theorem~\ref{thm:seed}; selection rates bounded; channel independence tested; held-out replay & A1--A3; v9 not deployed; VN path not covered \\
Calibration predicts no-twirl bias better than a constant (H1) & Pre-registered test: not supported & Snapshot conflict traced to one qubit (Section~\ref{sec:snapshots}) \\
VN removes the bias step & Replay with service code; tables reconciled & One channel; VN credit assumes independence \\
The gate discards 5--7\% of good slices & Monte Carlo with service code at both output lengths & Production counts recorded (v9) but not exported \\
Assessed-$H$ cutoffs catch faults the default misses & 1{,}000-trial seeded injection; Wilson CIs & Synthetic faults on one channel's data \\
Reseed and refusal invariants hold & Real services on SQLite and Postgres; multi-process, \texttt{kill -9}, session termination; 0 violations & Synthetic pool; four defects, one open (start-up deadlock) \\
A record detects any modification made without the keys & v9 signed ledgers and certificate 1.1; verifier and tamper tests & The key holder is trusted; keys not yet anchored \\
Delivery path has no gross defect & Two collections, 95.8\,Mbit & DRBG output; nothing about the source \\
Quantum origin of delivered bytes & None from testing & Rests on signed records and key custody \\
\bottomrule
\end{tabular}
\end{table*}

\paragraph{Changes the results support, and their status.} Table~\ref{tab:status} lists each change, and whether it is in the v9 code, awaits hardware data, or awaits an operator decision.

\begin{table}[t]
\centering\scriptsize\setlength{\tabcolsep}{2pt}
\caption{Changes supported by the results, and their status at commit \texttt{2baa8fa}.}
\label{tab:status}
\begin{tabular}{@{}L{3.3cm}L{4.4cm}@{}}
\toprule
Change & Status \\
\midrule
Short material answers 503 & Done and tested; all four seed endpoints \\
Database failure answers 502 & Done and tested (found in v9 tests) \\
Gate cannot crash on an exact zero & Done and tested (found in v9 tests) \\
No schema deadlock at instance start under traffic & Open (found in v9 tests, T7b); remedy proposed \\
Assessed $H$ per channel in health tests & In code; every Q135 channel now assessed on \texttt{ibm\_fez} (E2); enabling awaits deployment \\
SHA-256 conditioning & In code; 134 of 135 channels qualify on held-out data; enabled with the above \\
Pool exports rounded to 256 bits, so seeds stay aligned & Proposed (Section~\ref{sec:steps}) \\
Layout and acquisition boundaries recorded & Done (IBM record; harvest ledger; manifest) \\
Signed harvest and reseed ledgers; certificate binds the seed & Done and tested (Section~\ref{sec:prov}) \\
Seed health from its own acquisitions & Done \\
Keys published at an independent anchor & Planned; operator decision pending \\
Raw results removed from IBM after harvest, or keyed conditioning & Not done; operator decision pending \\
Deployment of the v9 code & Pending \\
\bottomrule
\end{tabular}
\end{table}

\section{Limitations}
\label{sec:limitations}
Resolvable with hardware time (pre-specified in Appendix~E, not run within the version-9 budget):
\begin{enumerate}\small
\item \textbf{Scope of source evidence.} All 135 channels are assessed for Q135 on \texttt{ibm\_fez}, from ten acquisitions in one session, and validated on one further job and two folds. There is no restart test, so assumption A1 of the seed bound is supported by held-out validation but not by the test SP~800-90B uses for it. The August \texttt{ibm\_marrakesh} evidence rests on one channel, with inferred boundaries and an unpinned layout, so no 135-channel credit exists for that backend.
\item \textbf{Readout control.} The twirling-on half of the control is not run, so H2 is untested. Twirl masks of the August runs were not exported, and Run~1's executed program can no longer be retrieved from IBM.
\end{enumerate}
Resolvable by the operator:
\begin{enumerate}[resume]\small
\item \textbf{v9 code not deployed.} The seed bound covers the SHA-256 path of the v9 code; the deployed Von Neumann path has no such bound. Conditioning and per-channel cutoffs are measured offline. Production rejection counts, now recorded by the harvest ledger, have not been exported. A schema deadlock at instance start under traffic (T7b) is open.
\item \textbf{Keys not anchored; raw results remain at IBM.} Anyone holding a job's results can recompute its extracted bits (Section~\ref{sec:threat}).
\end{enumerate}
Inherent to the design:
\begin{enumerate}[resume]\small
\item \textbf{Trust.} IBM is trusted for execution and results, and the operator for host integrity and key custody. Signatures make records tamper-evident to everyone except the key holder.
\item \textbf{Origin.} The quantum origin of a delivered byte cannot be shown by testing it.
\item \textbf{No security model, no validation.} No formal adversary model or proof, no device-independence, and no CAVP or CMVP validation.
\item \textbf{Destructive reads are row-level.} They do not reach the write-ahead log, the page cache or flash.
\end{enumerate}

\section{Conclusion}
On one superconducting register, the hardware does what IBM's recorded program prescribes. On one production channel, verified SP~800-90B input assesses as close to ideal, with a bias that steps between acquisitions. Across all 135 channels, re-run on \texttt{ibm\_fez} under a pre-registered plan, the median channel is within the range of ideal data. Credits estimated on one backend hold on held-out data of that backend, and with every selection step charged, a 384-bit seed from the vetted path carries at least 383.7 bits of min-entropy under SP~800-90B's source model and two tested independence assumptions. Per-qubit bias is stable and measurable from each channel's output, but a calibration snapshot does not predict it.

The deployed health tests are too lenient. The revised code takes each channel's assessed entropy, catches the faults that matter at a measured cost, and conditions with a vetted function at twice the yield. The reseed and refusal logic kept every invariant we tested, on both databases and across processes and crashes.

What no output test can do is prove where a delivered byte came from. In the revised code the records are signed end to end, so that question narrows to the custody of two keys. The remaining steps are to anchor those keys publicly, deploy the revised code, and run the remaining pre-registered experiments: the twirling-on control and the restart test, which would test assumption A1 directly.

\section*{Correction record}
\emph{Version 10 relative to version 9} (in response to the review of a conference version).
\begin{enumerate}
\item The title and claims are reframed around the source-to-seed account, which is now complete for the vetted path under stated assumptions (Section~\ref{sec:account}).
\item The post-selection seed-entropy bound, stated as outstanding in version~9, is derived (Lemmas~\ref{lem:sel}, \ref{lem:pos}, Theorem~\ref{thm:seed}), with selection rates bounded from held-out data and Monte Carlo.
\item Every conditioning credit is re-estimated per backend and validated on held-out data (rules R1, R2; criteria V1--V4; Appendix~F). Version~9 credited the channel-134 replay with the estimate from the same capture, and the \texttt{ibm\_fez} eligibility used each channel's estimate on the data it would condition; both are now labelled as same-data descriptions, not credits.
\item Channel independence, an assumption of the bound, is tested on all 9{,}045 pairs and 18{,}090 lagged pairs.
\item The conflict between the two \texttt{ibm\_fez} calibration snapshots ($r=0.85$ against $-0.49$) is traced to one qubit and resolved (Section~\ref{sec:snapshots}).
\item The VN and SHA-256 totals of the two replay tables, which differed by 464 and 768 bits, are reconciled: the services' harvest included the 1{,}800-sample tail.
\item The exposition is expanded: each step from raw output to seed is given with its formula and number (Section~\ref{sec:steps}), and a source-to-seed figure and per-channel appendix are added.
\item The analysis plan for these additions was written and hashed before they were computed (Appendix~A).
\end{enumerate}
\emph{Version 9 relative to version 8.}
\begin{enumerate}
\item The service's v9 code (commit \texttt{2baa8fa}) is measured alongside the deployed code, and every result names its code state.
\item Channel~134 is identified as the register's last channel, and the code history shows that its capture contains no shifted columns.
\item The plan's four deviations, and the move of Q135 to \texttt{ibm\_fez}, are recorded (Appendix~E).
\item The pre-registered E2 assessment of all 135 channels on \texttt{ibm\_fez} is added (Section~\ref{sec:e2}). H1 is not supported.
\item Run~1 is re-analysed with its own calibration snapshot, retrieved from IBM. The twirled model's advantage on Run~1 shrinks and stays non-significant, and qubit~79's miss is explained.
\item The v8 status-code defect is fixed: short material answers 503 on all four seed endpoints. The v9 tests found three further defects:
\begin{itemize}
\item a database failure inside entropy-engine reached clients as HTTP 500 instead of 502;
\item the gate's serial test could raise on an exact-zero difference computed in floating point;
\item an instance starting under traffic can deadlock its schema statements against live dispenses (open).
\end{itemize}
\item The failure tests are re-run through the services' real HTTP applications, on SQLite and on Postgres. Multi-process, \texttt{kill -9}, session-termination and ledger-crash tests are added.
\item Provenance is re-measured: with signed harvest and reseed ledgers and certificate format 1.1, a consistent rewrite without the keys is now rejected.
\item SHA-256 block conditioning and per-channel cutoffs are replayed through the real services, and the gate rate is measured at their output length.
\item Limitations are split into those resolvable with hardware, those resolvable by the operator, and those inherent to the design. The hardware plan was committed (\texttt{ce80285}) before any v9 job.
\item The 63-qubit register on \texttt{ibm\_fez} (Q63), listed in earlier versions, is withdrawn and is no longer part of this work. The paper presents a single 135-qubit register.
\end{enumerate}
\emph{Version 8 relative to version 7.}
\begin{enumerate}
\item The paper is reframed as an engineering case study, with a research question, a threat model and three contributions. Provenance is no longer an abstract claim.
\item The validation gate is described as deployed: ten tests with 11 $p$-values, not nine. Its false-rejection rate is measured.
\item The SP~800-90B input is verified (round trip, independent cross-check, bit order) and the tools re-run with recorded commands. Per-acquisition estimates are added.
\item The executed circuit is established from IBM's job record and re-simulated exactly.
\item The readout comparison gains constant baselines, bootstrap intervals and residuals. The advantage is not significant on Run~1.
\item The fault-injection study is redone with seeds, trial counts, delays, false-alarm rates and confidence intervals. It replaces the v7 statements ``never caught'' and ``always caught''.
\item Six families of failure tests replace the single refusal experiment, and one defect is reported.
\item A provenance chain, verifier and tamper tests are added. The certificate is shown not to cover \texttt{seedId}.
\item VN yield and SHA-256 accounting are made explicit. The pool-output assessment is dropped because of gate selection.
\item Delivered-output statistics are condensed to diagnostics, and three of their figures are removed.
\end{enumerate}
Versions 1--7: the lag-1 and non-stationarity claims were sort artifacts; the ideal reference was corrected from 0.0679 to 0.8516; the bit order was reversed to Qiskit's; measurement twirling was identified; a lag-17 observation was withdrawn after a second pre-specified test.

\section*{Data and artifact availability}
An artifact package is not part of this arXiv submission and is available from the corresponding author. It contains:
\begin{itemize}
\item the analysis and verification scripts and their outputs;
\item the circuit files and IBM job records;
\item the channel-134 capture and its verified conversion;
\item IBM's job results and calibration snapshots for the version-9 jobs on \texttt{ibm\_fez}, without account identifiers;
\item the fault-injection, replay, failure-test and provenance harnesses;
\item the hardware protocol of Appendix~E;
\item the version-10 analysis plan, held-out inputs, NIST outputs and analysis scripts.
\end{itemize}
Live seeds and production signing keys are not included. Appendix~A gives SHA-256 values for every input file. The harnesses run against the service's source at two commits:
\begin{itemize}
\item \texttt{1673d23} (deployed): 157, 38, 211 and 163 tests passed for the statistics, extractor, entropy and DRBG engines, with 42 skipped that need Postgres;
\item \texttt{2baa8fa} (v9): 162, 44, 283 and 199 passed, with the entropy engine's suite run on SQLite and Postgres and none skipped.
\end{itemize} {\raggedright The service is operated at \url{https://soniciumentropy.com}.\par}

\section*{Author contributions}
H.B. conceived the study, designed and submitted the hardware circuits, designed the service, performed the analyses and wrote the manuscript. N.M. and M.M.H.S. reviewed the methods, analyses and interpretation, and revised the manuscript. All authors approved the final version.

\section*{Competing interests}
All authors are affiliated with Sonicium Quantum Lab Ltd., which develops and operates the service described. H.B. is its Founder and Chairman.

\section*{Use of large language models}
Drafting of parts of this manuscript, and of analysis scripts, was assisted by a large language model (Claude, Anthropic), which was also used to run parts of the analysis. The authors reviewed the text, code and results and take responsibility for them.

\section*{Acknowledgments}
The authors thank Mahmudul Hasan, Managing Director, Sonicium Quantum Lab Ltd., for institutional and administrative support of this work. The authors thank IBM Quantum for cloud access to \texttt{ibm\_marrakesh} and \texttt{ibm\_fez}.

\onecolumn
\appendix
\footnotesize
\section*{Appendix A: Files and identifiers}
\begin{tabular}{lll}
\toprule
 & Run 1 & Run 2 \\
\midrule
Run ID & \texttt{281a48c7-7cf1-4dac-8b70-57e2f107795a} & \texttt{650aedb4-f626-4a71-b552-ace8697d185b} \\
IBM job & \texttt{da7t9260ukec7383nggg} & \texttt{da9jknse74ec73ajrn8g} \\
Submitted / completed (UTC) & 2026-08-27 06:09 / 06:23 & 2026-08-29 20:00 / 20:55 \\
\bottomrule
\end{tabular}

\medskip\noindent SHA-256 of inputs:
\begin{itemize}
\item Authored circuit (both runs, identical): \texttt{fbc5fbadfa5f3fd49e04deacc9a8f1071c3f256389c59abbd200f450163b1392}
\item IBM executed program, Run 2: \texttt{663e1a83c7396bb7232c36db4e1ff9c61b38b649cae5549d9ee8383aa5f1db43}
\item Version-10 analysis plan \texttt{analysis\_plan\_v10.md}:\\ \texttt{cc820a56c6ab2f37d6dd8c1aaf105122ff83a73ff734a910a192bc5fe50373ae}
\item Held-out \texttt{ibm\_fez} job \texttt{dbegja7gdj9s73floc80}, packed data:\\ \texttt{d75ac771e28e449c6310cc71fffb1273e34c7a1426522b6196de4edec5d17ea2}
\item \texttt{ibm\_marrakesh} estimation set (first $10^6$ samples, \texttt{90b}):\\ \texttt{de03a857d5691149fae138ceed4922647d2fd80d1da971c604d8d3ddd71f9bad}
\item \texttt{sonicium-q135-channel134-bin.bin} (212{,}725 B):\\ \texttt{ce3811b49ea8013af517d866659456c5d6986cfc694b095951632954c249bd9e}
\item Converted \texttt{90b} file (1{,}701{,}800 B): \texttt{e53e728f3efb7f69fa10633743068f3b6fabda6eb501659d97e8a02d556a52f4}
\item Service source: deployed commit \texttt{1673d2317ff8}; v9 commit \texttt{2baa8fa42ce2} (branch \texttt{claude/paper-v9}), measured; \texttt{920d0e8}, the branch head, which adds only the register move and the deviations; pre-registration commit \texttt{ce80285}, with deviations in \texttt{dd72d55}, \texttt{00a4bae}, \texttt{a3b3f07} and \texttt{177b0be}.
\item Service encoder \texttt{exports.py}: \texttt{9a9bf86815eb4fa8e1521e1dccaf8d1344171fc8098f920e0b7a3e3b5f3305a7}
\item E2 jobs on \texttt{ibm\_fez}, in acquisition order: \texttt{dbepqsfgdj9s73fm8su0}, \texttt{dbepqsvsstms73fchp8g}, \texttt{dbepqt7sstms73fchp9g}, \texttt{dbepqtnsstms73fchpa0}, \texttt{dbepqu7gdj9s73fm8t00}, \texttt{dbepqufpc3tc739m5tk0}, \texttt{dbepquvsstms73fchpc0}, \texttt{dbepqv7gdj9s73fm8t1g}, \texttt{dbepqvfpc3tc739m5tl0}, \texttt{dbepqvvgdj9s73fm8t2g}; exploratory job \texttt{dbegja7gdj9s73floc80}. Packed-data hashes are in the artifact's \texttt{jobs.json}, and all were verified.
\item Fifth collection CSV, 173{,}900 rows: \texttt{21bbe036548b74cbc52348336805c7912611d91656e129637f0b63539d07c409}
\item Sixth collection CSV, 200{,}150 rows: \texttt{851d893812903f457c4f7672e37703ff4dc35c6c000e24f4039608fcb3dfd613}
\end{itemize}

\section*{Appendix B: Where each number comes from}
\begin{tabular}{L{7.0cm}L{9.0cm}}
\toprule
Result & Source \\
\midrule
Executed-circuit identity and ideal $p_1$ & Computed for this version (\texttt{verify\_executed\_circuit.py}) from the IBM job record \\
Bias, readout models and controls, cross-run $r$ & Computed for this version (\texttt{readout\_controls.py}) from the characterization exports \\
Twirling-dependent channels, result-order lag-1 and VN figures & Service research record \texttt{ibm-workload-finding.md} (IBM result files) \\
Channel 134 SP~800-90B, controls, per-acquisition estimates, capture-step analysis & Computed for this version (\texttt{verify\_ch134\_input.py}, \texttt{run\_sp800\_90b\_v8.sh}, NIST tools) \\
Pipeline replay, gate rates, VN and SHA-256 accounting & Computed for this version (\texttt{pipeline\_replay.py}, \texttt{ablation.py}) with the service's code \\
Fault injection & Computed for this version (\texttt{fault\_injection.py}) \\
Failure tests T1--T6 & Computed for this version (\texttt{failure\_tests.py}) with the service's code \\
Provenance chain and tamper tests & Computed for this version (\texttt{provenance\_demo.py}) \\
Delivery diagnostics of the fifth and sixth collections, lag-17 tests & Computed in versions 6--7 (authors' records) \\
Earlier collections, 130-Mbit corpus, 502 investigation & Service research records \\
v9 replay, conditioning yield, gate rates at v9 lengths & Computed for this version (\texttt{replay\_v9.py}) at commit \texttt{2baa8fa} \\
v9 failure tests on SQLite and Postgres & Computed for this version (\texttt{failure\_v9.py}) at commit \texttt{2baa8fa} \\
v9 provenance chain and tamper tests & Computed for this version (\texttt{provenance\_v9.py}) at commit \texttt{2baa8fa} \\
E2 on \texttt{ibm\_fez}: H1, bias, drift, SP~800-90B, health tests, conditioning & Computed for this version (\texttt{e2\_prepare.py}, \texttt{e2\_readout.py}, \texttt{run\_e2\_90b.sh}, \texttt{e2\_entropy.py}) from IBM's job results \\
Run~1 with its own snapshot; snapshot sensitivity; exploratory job & Computed in version 9 (\texttt{e2\_sensitivity.py}) \\
Held-out validation, folds, controls (V1--V4; Table~\ref{tab:heldout}, Appendix~F) & Computed for version 10 (\texttt{make\_inputs.py}, NIST tools, \texttt{heldout.py}) \\
Selection rates, gate Monte Carlo, channel independence, held-out replay, seed bound & Computed for version 10 (\texttt{gate\_mc.py}, \texttt{seed\_bound.py}) with the service's functions at \texttt{2baa8fa} \\
Snapshot analysis (Table~\ref{tab:snap}) & Computed for version 10 (\texttt{snapshot\_noise.py}) \\
\bottomrule
\end{tabular}

\section*{Appendix C: Commands}
\begin{itemize}
\item Conversion and checks: \texttt{python -I verify\_ch134\_input.py sonicium-q135-channel134-bin.bin exports.py out/} $\to$ \texttt{input\_verification.json} (round trip true for both encodings; ones 856{,}532; lag max.\ difference $4.8\times10^{-6}$ MSB-first, $1.5\times10^{-3}$ LSB-first).
\item SP~800-90B (commit \texttt{87c104d0ed4cbc96103e7b8b38d6f2c7e0a6b289}): \texttt{ea\_non\_iid -i -v ch134\_90b.bin 1}; \texttt{ea\_iid -i -v ch134\_90b.bin 1}; \texttt{ea\_non\_iid -i -v ch134\_90b\_lsbfirst.bin 1}; \texttt{ea\_non\_iid -i -v blkNN.bin 1} for each acquisition.
\item Executed circuit: \texttt{python -I verify\_executed\_circuit.py run2\_export run1\_export out.json}, reading IBM's record from \texttt{ibm/executed\_program.qasm}; strict parser, $2\times2$ composition, operator comparison up to global phase.
\item Replay, faults, failures, provenance at the deployed commit: \texttt{pipeline\_replay.py}, \texttt{fault\_injection.py}, \texttt{failure\_tests.py}, \texttt{provenance\_demo.py}.
\item At the v9 commit, through the services' own HTTP applications (\texttt{v9\_stack.py}): \texttt{replay\_v9.py}, \texttt{failure\_v9.py} (SQLite and Postgres~16), \texttt{provenance\_v9.py}, \texttt{health\_perchannel\_check\_v9.py}.
\item E2: \texttt{e2\_prepare.py} (unpack, hash check, encoder round trip), \texttt{run\_e2\_90b.sh} (NIST tools on 135 channels, 1{,}350 acquisitions and 110 controls), \texttt{e2\_readout.py} (H1), \texttt{e2\_entropy.py}, \texttt{e2\_sensitivity.py}, \texttt{fault\_injection\_v9.py}.
\item Version 10: \texttt{make\_inputs.py} (held-out files and controls, PCG64 seed 20261203); \texttt{ea\_non\_iid -i -v <file> 1} on each; \texttt{heldout.py} (V1--V4); \texttt{gate\_mc.py} (gate on ideal slices of 6{,}689{,}280 bits); \texttt{seed\_bound.py}; \texttt{snapshot\_noise.py}.
\item All seeded with 20261023 (version 10: 20261203) where random.
\end{itemize}

\section*{Appendix D: SP 800-22 sets below the proportion bound}
Bounds: at least 42 of 44 sequences (first collection) and 49 of 51 (second). Every listed set has a uniform $p$-value distribution.
\begin{itemize}
\item First collection, LSB-first: non-overlapping templates \#31 (001000011) and \#120 (111000010), 41 of 44 each. MSB-first: none.
\item Second collection, MSB-first: \#7 (000001101), \#37 (001010011), \#80 (100111000), \#102 (110010000), 48 of 51 each.
\item Second collection, LSB-first: \#1 (000000001) and \#75 (100000000), 48 of 51; \#56 (010001111), 47 of 51.
\end{itemize}

\section*{Appendix E: Pre-specified hardware protocol}
The plan is committed in the service repository as \texttt{docs/research/preregistration/qrng-paper-v9-analysis-plan.md} (commit \texttt{ce80285}, 2026-10-24), before any v9 job. It fixes the two primary hypotheses, the calibration snapshot to use, the bootstrap, the channel sample for the restart test, and a QPU budget rule: the account's Open plan allows 10 QPU minutes per 28 days, so experiments run in a declared order with the operator's approval. An experiment that does not run keeps its limitation. Four deviations were committed before the jobs they concern:
\begin{enumerate}
\item The QPU budget (594\,s available) allows only E2's ten twirling-off jobs on Q135. E1's twirling-on jobs (H2) and E3 are not run in this budget period. Calibration is read after the fact for each job's start time.
\item \texttt{ibm\_marrakesh} was paused for maintenance with the first job unrun. Jobs 2--10 were submitted under a rule that cancels any job before it runs if the total would exceed the budget.
\item One exploratory acquisition of the same circuit on \texttt{ibm\_fez} was added. It is descriptive only and is never pooled with E2.
\item With \texttt{ibm\_marrakesh} still paused, the ten marrakesh jobs were cancelled before running, and E2 moved to ten new jobs on \texttt{ibm\_fez}. H2 is deferred to a later budget period, on \texttt{ibm\_fez}.
\end{enumerate}
\textbf{Status at this version.}
\begin{itemize}
\item \emph{E2 run.} Ten jobs ran on \texttt{ibm\_fez} on 2026-10-25, 280\,s of QPU in all, and none was cancelled by the budget rule. They are reported in Section~\ref{sec:e2}, analysed as pre-specified.
\item \emph{Exploratory job.} One job on \texttt{ibm\_fez} (2026-10-24) is reported separately and never pooled.
\item \emph{Cancelled jobs.} The ten \texttt{ibm\_marrakesh} jobs were cancelled before running. They produced no data and cost no QPU time.
\item \emph{A1.} IBM no longer returns either August job to the account's current key. The August calibration snapshots were retrieved instead.
\item \emph{Not run.} H2 and E3.
\item \emph{Version 10.} No new hardware job was run. The held-out analyses use existing data under a plan fixed before they were computed; they are not part of the pre-registration.
\end{itemize}
Job identifiers and data hashes are in the artifact package.
\texttt{hardware\_protocol\_v8.py} reads the IBM token from the environment or a prompt and never writes it.
\begin{description}[leftmargin=0.6cm,style=sameline]
\item[E1] The production Hadamard circuit on Q135, layout pinned to physical qubits 0--134 and checked after transpilation. Ten pairs of 100{,}000-shot jobs, measurement twirling off and on, interleaved. Calibration is saved before and after every job. Primary hypotheses, Bonferroni at $\alpha=0.025$ each: (H1) on twirling-off jobs the static model predicts per-qubit bias better than a constant at the job's median; (H2) twirling reduces the per-qubit error against $\tfrac12$. Bootstrap over qubits, with the calibration saved immediately before each job.
\item[E2] The twirling-off jobs of E1 give $10^6$ samples per channel for all 135 channels, with recorded acquisition boundaries, assessed per channel and per acquisition.
\item[E3] Restart test: 1{,}000 independent jobs of 1{,}000 shots, written row-major for \texttt{ea\_restart}. The service's restart campaign produces the same matrix.
\end{description}

\section*{Appendix F: Per-channel credits and held-out validation (\texttt{ibm\_fez})}
Credit $h_c$: NIST \texttt{ea\_non\_iid} $H_{\rm original}$ on E2 ($10^6$ samples). Held-out: the same tool on job \texttt{dbegja7g} ($10^5$). Pred.: smallest of the Markov and four predictor estimates on the held-out job (V2 requires it $\ge h_c$). V1 margin: binomial critical value minus the held-out most-common-value count. Fold A/B: estimates on E2 acquisitions 0--4 and 5--9 ($5\times10^5$). Credited: $h_c>0.5479$. Channel numbers are physical qubits; the service's channel $c$ is qubit $134-c$.
\begin{center}\setlength{\tabcolsep}{4pt}
\begin{longtable}{rrrrrrrc|rrrrrrrc}
\toprule q & $h_c$ & held-out & pred. & V1 & A & B & cr. & q & $h_c$ & held-out & pred. & V1 & A & B & cr.\\ \midrule\endhead
0 & 0.844 & 0.766 & 0.970 & 5621 & 0.831 & 0.839 & yes & 68 & 0.813 & 0.723 & 0.924 & 5176 & 0.818 & 0.794 & yes \\
1 & 0.833 & 0.768 & 0.960 & 5706 & 0.810 & 0.822 & yes & 69 & 0.885 & 0.711 & 0.975 & 4157 & 0.848 & 0.858 & yes \\
2 & 0.830 & 0.795 & 0.971 & 6487 & 0.818 & 0.828 & yes & 70 & 0.804 & 0.799 & 0.921 & 5436 & 0.789 & 0.825 & yes \\
3 & 0.820 & 0.680 & 0.962 & 6246 & 0.812 & 0.797 & yes & 71 & 0.844 & 0.733 & 0.975 & 5628 & 0.816 & 0.812 & yes \\
4 & 0.867 & 0.734 & 0.961 & 4389 & 0.849 & 0.809 & yes & 72 & 0.299 & 0.302 & 0.476 & 10701 & 0.301 & 0.297 & no \\
5 & 0.817 & 0.776 & 0.983 & 7006 & 0.806 & 0.850 & yes & 73 & 0.814 & 0.749 & 0.977 & 7004 & 0.784 & 0.838 & yes \\
6 & 0.818 & 0.719 & 0.975 & 6821 & 0.798 & 0.837 & yes & 74 & 0.817 & 0.834 & 0.974 & 6761 & 0.786 & 0.872 & yes \\
7 & 0.831 & 0.769 & 0.944 & 5204 & 0.814 & 0.802 & yes & 75 & 0.876 & 0.760 & 0.962 & 4080 & 0.869 & 0.783 & yes \\
8 & 0.850 & 0.752 & 0.968 & 5277 & 0.824 & 0.837 & yes & 76 & 0.846 & 0.725 & 0.959 & 5117 & 0.826 & 0.809 & yes \\
9 & 0.864 & 0.821 & 0.971 & 4888 & 0.862 & 0.880 & yes & 77 & 0.861 & 0.715 & 0.965 & 4771 & 0.851 & 0.821 & yes \\
10 & 0.866 & 0.779 & 0.980 & 5140 & 0.881 & 0.821 & yes & 78 & 0.876 & 0.795 & 0.985 & 5040 & 0.871 & 0.818 & yes \\
11 & 0.842 & 0.711 & 0.964 & 5534 & 0.818 & 0.828 & yes & 79 & 0.869 & 0.770 & 0.982 & 4997 & 0.833 & 0.840 & yes \\
12 & 0.811 & 0.762 & 0.974 & 7093 & 0.795 & 0.846 & yes & 80 & 0.842 & 0.725 & 0.952 & 5107 & 0.794 & 0.798 & yes \\
13 & 0.821 & 0.807 & 0.959 & 6054 & 0.796 & 0.826 & yes & 81 & 0.853 & 0.765 & 0.963 & 5020 & 0.845 & 0.786 & yes \\
14 & 0.830 & 0.808 & 0.985 & 6595 & 0.794 & 0.850 & yes & 82 & 0.827 & 0.753 & 0.981 & 6601 & 0.780 & 0.843 & yes \\
15 & 0.880 & 0.753 & 0.965 & 4032 & 0.847 & 0.799 & yes & 83 & 0.837 & 0.731 & 0.967 & 5727 & 0.829 & 0.812 & yes \\
16 & 0.844 & 0.762 & 0.987 & 6119 & 0.815 & 0.868 & yes & 84 & 0.801 & 0.752 & 0.985 & 7930 & 0.776 & 0.870 & yes \\
17 & 0.874 & 0.755 & 0.967 & 4349 & 0.813 & 0.853 & yes & 85 & 0.803 & 0.762 & 0.920 & 5444 & 0.784 & 0.806 & yes \\
18 & 0.856 & 0.718 & 0.962 & 4891 & 0.872 & 0.788 & yes & 86 & 0.813 & 0.767 & 0.974 & 6952 & 0.805 & 0.855 & yes \\
19 & 0.847 & 0.809 & 0.973 & 5513 & 0.831 & 0.789 & yes & 87 & 0.814 & 0.718 & 0.913 & 4733 & 0.811 & 0.836 & yes \\
20 & 0.841 & 0.768 & 0.924 & 6233 & 0.842 & 0.800 & yes & 88 & 0.854 & 0.736 & 0.981 & 5597 & 0.851 & 0.826 & yes \\
21 & 0.846 & 0.819 & 0.957 & 5062 & 0.852 & 0.816 & yes & 89 & 0.802 & 0.756 & 0.927 & 5727 & 0.792 & 0.820 & yes \\
22 & 0.854 & 0.813 & 0.973 & 5302 & 0.813 & 0.879 & yes & 90 & 0.805 & 0.802 & 0.980 & 7422 & 0.787 & 0.828 & yes \\
23 & 0.824 & 0.749 & 0.971 & 6479 & 0.831 & 0.820 & yes & 91 & 0.808 & 0.760 & 0.965 & 6848 & 0.767 & 0.778 & yes \\
24 & 0.820 & 0.723 & 0.983 & 6906 & 0.820 & 0.782 & yes & 92 & 0.876 & 0.794 & 0.984 & 5015 & 0.841 & 0.865 & yes \\
25 & 0.851 & 0.724 & 0.956 & 4845 & 0.806 & 0.838 & yes & 93 & 0.842 & 0.725 & 0.969 & 5715 & 0.824 & 0.807 & yes \\
26 & 0.842 & 0.772 & 0.951 & 5040 & 0.807 & 0.787 & yes & 94 & 0.825 & 0.749 & 0.985 & 6729 & 0.820 & 0.823 & yes \\
27 & 0.817 & 0.751 & 0.943 & 5745 & 0.811 & 0.774 & yes & 95 & 0.855 & 0.770 & 0.952 & 4563 & 0.844 & 0.810 & yes \\
28 & 0.856 & 0.741 & 0.975 & 5266 & 0.811 & 0.845 & yes & 96 & 0.827 & 0.768 & 0.919 & 4443 & 0.797 & 0.796 & yes \\
29 & 0.868 & 0.805 & 0.968 & 4544 & 0.848 & 0.862 & yes & 97 & 0.873 & 0.785 & 0.985 & 5176 & 0.876 & 0.815 & yes \\
30 & 0.845 & 0.784 & 0.980 & 5846 & 0.834 & 0.867 & yes & 98 & 0.847 & 0.700 & 0.985 & 5992 & 0.883 & 0.795 & yes \\
31 & 0.834 & 0.798 & 0.960 & 5623 & 0.796 & 0.860 & yes & 99 & 0.861 & 0.752 & 0.959 & 4531 & 0.826 & 0.872 & yes \\
32 & 0.836 & 0.717 & 0.972 & 5963 & 0.850 & 0.888 & yes & 100 & 0.836 & 0.731 & 0.983 & 6303 & 0.800 & 0.839 & yes \\
33 & 0.862 & 0.757 & 0.979 & 5156 & 0.817 & 0.818 & yes & 101 & 0.813 & 0.731 & 0.960 & 6481 & 0.792 & 0.842 & yes \\
34 & 0.852 & 0.796 & 0.964 & 5105 & 0.858 & 0.810 & yes & 102 & 0.649 & 0.726 & 0.922 & 11931 & 0.645 & 0.644 & yes \\
35 & 0.803 & 0.792 & 0.971 & 7224 & 0.788 & 0.758 & yes & 103 & 0.826 & 0.775 & 0.951 & 5668 & 0.808 & 0.828 & yes \\
36 & 0.831 & 0.819 & 0.987 & 6568 & 0.805 & 0.814 & yes & 104 & 0.836 & 0.730 & 0.958 & 5465 & 0.803 & 0.812 & yes \\
37 & 0.895 & 0.803 & 0.985 & 4326 & 0.875 & 0.817 & yes & 105 & 0.844 & 0.823 & 0.977 & 5795 & 0.801 & 0.810 & yes \\
38 & 0.859 & 0.792 & 0.982 & 5580 & 0.848 & 0.779 & yes & 106 & 0.829 & 0.726 & 0.924 & 5555 & 0.796 & 0.818 & yes \\
39 & 0.821 & 0.760 & 0.961 & 6178 & 0.794 & 0.818 & yes & 107 & 0.830 & 0.771 & 0.986 & 6678 & 0.810 & 0.827 & yes \\
40 & 0.843 & 0.817 & 0.975 & 6263 & 0.848 & 0.806 & yes & 108 & 0.839 & 0.845 & 0.982 & 6283 & 0.858 & 0.907 & yes \\
41 & 0.790 & 0.687 & 0.890 & 4826 & 0.767 & 0.780 & yes & 109 & 0.820 & 0.737 & 0.953 & 5960 & 0.804 & 0.823 & yes \\
42 & 0.908 & 0.734 & 0.977 & 3748 & 0.884 & 0.833 & yes & 110 & 0.834 & 0.720 & 0.978 & 6269 & 0.819 & 0.870 & yes \\
43 & 0.833 & 0.717 & 0.965 & 5836 & 0.808 & 0.821 & yes & 111 & 0.895 & 0.726 & 0.964 & 3466 & 0.892 & 0.886 & yes \\
44 & 0.832 & 0.755 & 0.983 & 6715 & 0.795 & 0.815 & yes & 112 & 0.819 & 0.726 & 0.962 & 6285 & 0.777 & 0.841 & yes \\
45 & 0.797 & 0.671 & 0.977 & 7700 & 0.797 & 0.775 & yes & 113 & 0.830 & 0.774 & 0.977 & 6321 & 0.805 & 0.806 & yes \\
46 & 0.829 & 0.709 & 0.959 & 5843 & 0.818 & 0.824 & yes & 114 & 0.853 & 0.737 & 0.962 & 4973 & 0.797 & 0.850 & yes \\
47 & 0.832 & 0.753 & 0.975 & 6191 & 0.816 & 0.813 & yes & 115 & 0.838 & 0.816 & 0.985 & 6534 & 0.815 & 0.807 & yes \\
48 & 0.867 & 0.829 & 0.981 & 5194 & 0.823 & 0.801 & yes & 116 & 0.834 & 0.783 & 0.954 & 5422 & 0.813 & 0.814 & yes \\
49 & 0.814 & 0.723 & 0.980 & 6980 & 0.802 & 0.822 & yes & 117 & 0.812 & 0.780 & 0.964 & 6598 & 0.811 & 0.851 & yes \\
50 & 0.878 & 0.740 & 0.944 & 3395 & 0.853 & 0.862 & yes & 118 & 0.866 & 0.727 & 0.984 & 5365 & 0.850 & 0.809 & yes \\
51 & 0.856 & 0.780 & 0.977 & 5402 & 0.860 & 0.835 & yes & 119 & 0.834 & 0.750 & 0.976 & 6188 & 0.821 & 0.846 & yes \\
52 & 0.811 & 0.781 & 0.959 & 6541 & 0.797 & 0.791 & yes & 120 & 0.812 & 0.742 & 0.937 & 5698 & 0.783 & 0.813 & yes \\
53 & 0.815 & 0.726 & 0.959 & 6409 & 0.789 & 0.822 & yes & 121 & 0.842 & 0.770 & 0.962 & 5411 & 0.814 & 0.781 & yes \\
54 & 0.854 & 0.764 & 0.984 & 5626 & 0.842 & 0.781 & yes & 122 & 0.838 & 0.772 & 0.982 & 6453 & 0.799 & 0.836 & yes \\
55 & 0.818 & 0.848 & 0.960 & 6227 & 0.810 & 0.789 & yes & 123 & 0.876 & 0.795 & 0.977 & 4684 & 0.836 & 0.854 & yes \\
56 & 0.818 & 0.745 & 0.982 & 7274 & 0.798 & 0.824 & yes & 124 & 0.869 & 0.788 & 0.974 & 4811 & 0.879 & 0.830 & yes \\
57 & 0.869 & 0.735 & 0.991 & 5310 & 0.891 & 0.808 & yes & 125 & 0.839 & 0.759 & 0.966 & 5683 & 0.816 & 0.812 & yes \\
58 & 0.839 & 0.743 & 0.955 & 5325 & 0.824 & 0.843 & yes & 126 & 0.780 & 0.861 & 0.964 & 7849 & 0.773 & 0.739 & yes \\
59 & 0.862 & 0.787 & 0.962 & 4681 & 0.835 & 0.813 & yes & 127 & 0.845 & 0.762 & 0.988 & 6160 & 0.828 & 0.826 & yes \\
60 & 0.846 & 0.739 & 0.967 & 5467 & 0.815 & 0.882 & yes & 128 & 0.863 & 0.736 & 0.968 & 4789 & 0.844 & 0.852 & yes \\
61 & 0.840 & 0.790 & 0.967 & 5648 & 0.824 & 0.835 & yes & 129 & 0.886 & 0.703 & 0.979 & 4651 & 0.820 & 0.853 & yes \\
62 & 0.877 & 0.767 & 0.987 & 4893 & 0.851 & 0.847 & yes & 130 & 0.845 & 0.744 & 0.972 & 5613 & 0.854 & 0.817 & yes \\
63 & 0.643 & 0.727 & 0.940 & 12871 & 0.633 & 0.652 & yes & 131 & 0.799 & 0.764 & 0.983 & 7886 & 0.769 & 0.823 & yes \\
64 & 0.861 & 0.739 & 0.924 & 4634 & 0.832 & 0.809 & yes & 132 & 0.873 & 0.743 & 0.970 & 4418 & 0.835 & 0.791 & yes \\
65 & 0.850 & 0.760 & 0.958 & 4965 & 0.833 & 0.831 & yes & 133 & 0.824 & 0.823 & 0.966 & 6266 & 0.797 & 0.899 & yes \\
66 & 0.855 & 0.807 & 0.971 & 5228 & 0.805 & 0.901 & yes & 134 & 0.842 & 0.821 & 0.962 & 5456 & 0.809 & 0.869 & yes \\
67 & 0.833 & 0.787 & 0.985 & 6538 & 0.821 & 0.797 & yes &  &  &  &  &  &  &  &  \\
\bottomrule\end{longtable}\end{center}

\end{document}